\documentclass[12pt]{article}

\usepackage{amsmath}
\usepackage{amssymb}
\usepackage{graphicx}
\usepackage{subcaption}
\usepackage{caption}
\usepackage{commath}
\usepackage[left=2.0cm,right=2.0cm,top=2.5cm,bottom=2.5cm]{geometry}
\usepackage{mathrsfs}
\usepackage{float}
\usepackage{multirow}
\usepackage[utf8]{inputenc}
\usepackage{makecell}

\usepackage[
    colorlinks=true,
    linkcolor=red,
    citecolor=blue,
    urlcolor=blue
]{hyperref}

\begin{document}

\newcommand{\sheptitle}
{A realization of one-zero texture Majorana neutrino mass matrices with modular $A_4$ symmetry in the minimal seesaw}
\newcommand{\shepauthor}
{Raisa Imtiaz \footnote{ E-mail: rs\_raisaimtiaz@dibru.ac.in}
and Chandan Duarah \footnote{E-mail: chandanduarah@dibru.ac.in}}
\newcommand{\shepaddress}
   { Department of Physics, Dibrugarh University,
               Dibrugarh - 786004, India }
\newcommand{\shepabstract}
{

Key-words: }
%888888888888888888888888888888888888888888888888888888888888888888888888
\begin{titlepage}
\begin{flushright}
%hep-ph/yymmnnn
\end{flushright}
\begin{center}
{\large{\bf\sheptitle}}
\bigskip\\
\shepauthor
\\
\mbox{}\\
{\it\shepaddress}\\
\vspace{.5in}
{\bf Abstract}
\bigskip
\end{center}
\setcounter{page}{0}

We investigate the realization of six independent one-zero textures of the effective Majorana neutrino mass matrix within a modular $A_4$-symmetric framework. The neutrino masses are generated through a minimal Type-I seesaw mechanism involving two right-handed neutrinos. These textures are constructed through appropriate assignments of $A_4$ representations and modular weights, with Yukawa couplings described by modular forms. We perform a numerical analysis of all six textures for both normal and inverted mass orderings to assess their compatibility with current neutrino oscillation data. Our results indicate that only the $G_4$ and $G_5$ textures remain phenomenologically viable in the inverted ordering scenario. Furthermore, these textures exhibit a strong correlation between the Dirac CP-violating phase $\delta$ and the atmospheric mixing angle $\theta_{23}$. In particular, both textures favour nearly maximal CP violation, with $\delta$ close to $90^\circ$ or $270^\circ$, while allowing $\theta_{23}$ to lie in the upper octant, in agreement with the preference of the global NuFIT 6.0 analysis for the IO scenario.

\shepabstract Lepton mixing, one-zero texture mass matrix, modular $A_4$ symmetry, minimal seesaw.
\end{titlepage}

%%%%%%%%%%%%%%%%%%55555555555555555555555

\section{Introduction}
\indent The discovery of neutrino oscillations has firmly established that neutrinos possess non-zero masses and undergo flavor mixing, providing one of the most compelling pieces of evidence for physics beyond the Standard Model (SM)~\cite{PDG:2024}. Over the last two decades, remarkable progress in neutrino experiments has led to increasingly precise measurements of the leptonic mixing angles and mass-squared differences. The current global analyses of solar, atmospheric, reactor and accelerator neutrino data have significantly improved our understanding of the neutrino sector, revealing a pattern characterized by large leptonic mixing and tiny neutrino masses~\cite{Esteban:2024qsm}. Despite these achievements, several fundamental questions remain unanswered, including the origin of neutrino masses, the mechanism responsible for lepton flavor mixing, the nature of neutrinos and the underlying symmetry governing the flavor structure of leptons. A particularly useful framework for studying neutrino mass models is the flavor basis, in which the charged-lepton mass matrix is diagonal. In this basis, the entire flavor structure of the lepton sector is encoded in the effective neutrino mass matrix, allowing a direct connection between its texture and experimentally measurable quantities~\cite{PDG:2024,Frampton:2002yf}. Consequently, specific patterns of the neutrino mass matrix can provide valuable information about the underlying mechanism responsible for neutrino mass generation. Among the various approaches proposed in the literature, texture-zero structures have attracted considerable attention because they reduce the number of free parameters and lead to predictive relations among neutrino masses, mixing angles, and CP-violating phases~\cite{Lashin:2012bb,Gautam:2015kya}.

Texture-zero structures in neutrino mass matrices have been extensively studied as an important approach toward understanding the origin of lepton flavor mixing and reducing the number of free parameters in neutrino mass models \cite{Frampton:2002yf,Merle:2006du,Ludl:2014lpa}. A particularly interesting class is provided by one-zero textures, where one of the six independent elements of the Majorana neutrino mass matrix is zero. Compared with two-zero textures, one-zero textures are less restrictive and
therefore remain compatible with a broader region of the experimentally allowed parameter space, while still yielding non-trivial correlations among neutrino
masses, mixing parameters, and CP-violating phases. The phenomenology of the six possible one-zero texture structures has been systematically studied using the available neutrino oscillation data, with all six structures found to be phenomenologically viable in the corresponding analyses \cite{Lashin:2012bb,Gautam:2015kya}. One-zero textures have also been studied under additional constraints, such as a vanishing neutrino mass or vanishing trace, leading to further phenomenological restrictions on the allowed structures \cite{Gautam:2015kya,Singh:2018}. Related studies have also explored texture-zero structures in the inverted mass order and in the inverse neutrino mass matrix \cite{Lavoura:2005}. Due to their predictive nature and compatibility with current experimental data, one-zero textures provide an interesting framework for studying neutrino mass models and motivate the present work.

Understanding the origin of neutrino masses and the observed structure of lepton mixing remains one of the central challenges in particle physics. Numerous theoretical frameworks have been proposed to account for the tiny neutrino masses and the peculiar pattern of lepton mixing. In this regard, discrete non-Abelian flavor symmetries have been widely investigated as a guiding principle to explain lepton mixing patterns and mass hierarchies in a symmetry-based framework. One of the earliest and most influential attempts to explain the lepton mixing structure using discrete flavor symmetries \cite{Ma:2001dn} was proposed by Ernest Ma and G. Rajasekaran, who explored the role of the discrete non-Abelian group $A_4$ (the tetrahedral / even permutations of 4 objects) in a renormalizable leptonic model. Their studies demonstrated that such symmetries can provide a natural and predictive organizing principle for the flavor sector, laying the groundwork for a wide class of neutrino mass models based on discrete symmetries. Building on this idea, Guido Altarelli and Ferruccio Feruglio proposed a concrete realization of the $A_4$ flavor symmetry \cite{Altarelli:2005yx,Altarelli:2006kg} that naturally leads to the tri-bimaximal (TBM) mixing matrix at leading order. The model introduced flavon fields and specific vacuum alignment mechanisms to generate the desired lepton mixing structure. Although highly predictive at leading order, the framework requires higher order corrections to accommodate the experimentally observed non-zero value of the reactor angle.

The modular invariance approach to flavor model building was systematically developed by Feruglio \cite{Feruglio:2017spp}, who showed that modular symmetry can provide a new perspective on the construction of flavor models based on discrete symmetries. In this framework, Yukawa couplings are promoted to modular forms of a complex modulus $\tau$ and transform non-trivially under finite modular groups $\Gamma_N$. For specific levels $N$, these groups are isomorphic to well-known discrete symmetries such as $\Gamma_2 \simeq S_3$~\cite{Kobayashi:2018vbk,Kobayashi:2018rad,Kobayashi:2019xvz,Okada:2019xqk}, $\Gamma_3 \simeq A_4$~\cite{Zhang:2020qey,King:2020qaj,Blum:2007jz,Koba:2018vbk,Nomura:2019lnr}, $\Gamma_4 \simeq S_4$~\cite{Penedo:2018nmg,Kili:2019vhv,K:2019mna}, and $\Gamma_5 \simeq A_5$~\cite{Novichkov:2018ovf,D:2019zxk}. Unlike conventional flavor models that necessarily require flavon fields and their non-trivial vacuum alignments to break the symmetry, modular invariant theories offer the possibility of constructing models without any flavon fields, where the vacuum expectation value of the modulus $\tau$ alone is responsible for flavor symmetry breaking. Nevertheless, flavon fields may still be introduced in extended constructions if additional structure or phenomenological flexibility is desired. In minimal realizations, neutrino masses, mixing angles, and CP phases can be predicted almost entirely in terms of the single complex parameter $\tau$, thereby providing a more constrained and predictive framework while reducing the vacuum alignment complications present in conventional flavor models. In the work \cite{Wang:2020lxk} , modular $A_4$ symmetry was implemented within a minimal Type-(I+II) seesaw framework. The model introduces one right-handed neutrino and two Higgs triplets, all transforming as trivial one-dimensional irreducible representations, to explain neutrino masses, mixing, and CP violation. Further studies like \cite{Kashav:2021zir} considers a Type-(I+II) seesaw framework with two right-handed neutrinos, where the Type-I contribution leads to a scaling neutrino mass matrix and the Type-II contribution breaks the scaling structure, allowing realistic neutrino masses and mixing. In a subsequent work \cite{Singh2024}, a Type-I Dirac seesaw model with three right-handed neutrinos and three heavy Dirac fermions, in which modular forms determine the Yukawa couplings without requiring additional flavon fields, while also addressing leptogenesis. The comprehensive review \cite{Ding:2024xyz} provides a systematic overview of neutrino mass models based on modular symmetry. It discusses modular symmetry as a framework for understanding neutrino mass, mixing, and flavor structure, with particular emphasis on finite modular groups and modular forms.

 In recent years, texture-zero structures have also been explored in the context of modular flavor symmetries. In the work \cite{Lu:2020fbd}, modular forms were shown to provide a natural origin for texture-zero structures through suitable assignments of modular representations and weights. A comprehensive analysis based on $\Gamma'_3\simeq T'$ was performed, yielding viable descriptions of fermion masses and flavor mixing with relatively few free parameters. In another study \cite{Zhang:2020qey}, the author shows that viable two-zero textures of the Majorana neutrino mass matrix can be realized using modular $A_4$ symmetry without introducing flavons, with neutrino masses generated through either the Weinberg operator or the type-I seesaw mechanism. A more systematic study of texture-zero patterns within $\Gamma'_3\simeq T'$ was presented in Ref.~\cite{Ding:2023xyz}, where phenomenologically viable lepton mass structures and their predictions for mixing parameters, CP violation, and neutrino masses were investigated. These studies demonstrate that modular symmetries provide a predictive framework for constructing phenomenologically viable texture-zero structures in the lepton sector. More recently, two-zero textures were also realized in a three-loop radiative neutrino mass model based on modular $A_4$ symmetry, where the texture structure is controlled by the assignments of the right-handed charged leptons \cite{Nomura:2024xyz}.

To the best of our knowledge a comprehensive study of realization of all the six one zero texture Majorana neutrino mass matrices  using modular $A_4$ symmetry is lacking in the literature. In the present work, we investigate the realization and phenomenological viability of all the six one-zero texture Majorana neutrino mass matrices within the framework of modular \(A_4\) symmetry. The model is constructed in an N=1 supersymmetric framework based on the modular group \(\Gamma_3\simeq A_4\). Different matter superfields transform under suitable $A_4$ representations along with definite modular weights. The Yukawa couplings in the lepton sector expressed in terms of modular forms that depend on the complex modulus $\tau$. The vacuum expectation value of $\tau$ leads to the spontaneous breaking of modular flavour symmetry. In the charged lepton sector, the choice of $A_4$ representation and modular weights of the lepton doublets and right handed charged leptons leads to a diagonal charged-lepton mass matrix. This ensures that the entire lepton mixing pattern is determined solely by the neutrino sector. Consequently, the PMNS mixing matrix is identified with the unitary matrix $U_\nu$ that diagonalizes the light-neutrino Majorana mass matrix. To generate light neutrino masses, we employ a minimal Type-I seesaw scenario with two right-handed neutrino superfields, $N_1^c$ and $N_2^c$. The minimal Type-I seesaw mechanism leads to an effective light-neutrino Majorana mass matrix, allowing the realization of different one-zero textures through suitable choices of modular weights and field assignments. One of the key observations in the present model is that the one-zero textures $G_1$, $G_2$ and $G_3$ are realized without introducing any flavon field, while to realize  the remaining three textures ($G_4$, $G_5$ and $G_6$), we introduce an additional flavon field $\phi$. In order to achieve $G_1$, $G_2$ and $G_3$ textures we impose certain equality condition to obtain the vanishing mass matrix element. However, in the realization of $G_4$, $G_5$ and $G_6$ textures using additional flavon field $\phi$ we find that no such imposed condition is required. The vanishing mass matrix elements naturally arise in the model. We then perform a detailed numerical analysis of these textures by examining their compatibility with current neutrino oscillation data for both normal and inverted mass order. We also investigate the correlations among the model parameters and the resulting neutrino observables to identify the predictive features of the viable textures.

 The rest of the paper is organized as follows: in Section~2 we outline the basics of the modular symmetry,
modular forms, and the modular-invariant supersymmetric framework used in the present work. In Section~3, we briefly review the one-zero texture of the Majorana neutrino mass matrices and the minimal Type-I seesaw framework. In Section~4, we present the detail of the model building approach to realize the six one-zero textures Majorana neutrino mass matrices within modular $A_4$ symmetry using suitable $A_4$ representations, modular
weights, and modular forms. The numerical analysis and the resulting phenomenological predictions are presented in Section~5. Finally, Section~6 is devoted to summary and discussion.

\section{Ingredients of modular invariant flavor theories}

\indent In this section, we briefly review the essential ingredients of modular-invariant flavor theories relevant to the present work. We introduce the modular group and its finite subgroups, discuss the transformation properties of matter fields and modular forms, and summarize the modular forms of ($\Gamma_3 \simeq A_4$) that will be used to build the neutrino mass model.
\subsection{The modular group and the modular symmetry}

\indent The starting point of modular symmetry is the special linear group $SL(2,\mathbb{Z})$, denoted by $\Gamma$ and called homogeneous modular group. It is defined as the set of all $2\times2$ matrices with integer entries and unit determinant,

\begin{equation}
SL(2,\mathbb Z)=
\left\{
\begin{pmatrix}
a & b\\
c & d\\
\end{pmatrix}
\Bigg|
a,b,c,d\in\mathbb Z;
ad-bc=1
\right\}.
\end{equation}

The group $\Gamma$ acts on a complex modulus $\tau$ that belongs to the upper-half of the complex plane $({\rm Im}\tau>0)$. The group element $\gamma$ acts on $\tau$ through the linear fractional transformation \cite{Feruglio:2017spp, Ding:2024xyz};

\begin{equation}
\tau \rightarrow \tau^\prime=\gamma\tau
=\frac{a\tau+b}{c\tau+d},
\qquad
\gamma=
\begin{pmatrix}
a & b\\
c & d\\
\end{pmatrix}
\in SL(2,\mathbb Z).
\end{equation}

It is important to note that the matrices $\gamma$ and $-\gamma$ produce the same transformation on $\tau$. Therefore, the matrices $\pm I$ act trivially on the modulus field and are physically indistinguishable. It leads to the projective modular group
$PSL(2,\mathbb Z)
\equiv
SL(2,\mathbb Z)/{\pm I}$, where I refers to the two-dimensional identity matrix. The projective modular group is simply called as modular group, denoted by $\bar{\Gamma}\equiv PSL(2,\mathbb Z)$. $\bar{\Gamma}$ is generated by the two elements
\begin{equation}
S=
    \begin{pmatrix}
        0 & 1\\
        -1 & 0\\
    \end{pmatrix},
    \qquad
    T=\begin{pmatrix}
        1 & 1\\
        0 & 1\\
    \end{pmatrix}
\end{equation} satisfying the relation
$S^2=(ST)^3=\mathbb{I}$. These generators act on the complex modulus $\tau$ as
\begin{equation}
    S:\tau\rightarrow-\frac{1}{\tau},
    \qquad
T:\tau\rightarrow\tau+1.
\end{equation}
A series of infinite normal subgroups of $\Gamma$, denoted by $\Gamma (N)$, (N=1,2,3,...) is defined as 
\begin{equation}
\Gamma(N)=
\left\{
\begin{pmatrix}
a & b\\
c & d
\end{pmatrix}
\in SL(2,\mathbb{Z})
\;\middle|\;
\begin{pmatrix}
a & b\\
c & d
\end{pmatrix}
\equiv
\begin{pmatrix}
1 & 0\\
0 & 1
\end{pmatrix}
\pmod{N}
\right\}.
\end{equation}

It is called the principal congruence subgroup of level N.
It follows that $\Gamma(1)=\Gamma$, whereas the groups $\Gamma(N)$ with $N\geq2$ form infinite normal subgroups of the modular group. The modular group relevant for physical applications is the projective principal congruence subgroup, which is defined as $\bar{\Gamma}(N) \equiv \Gamma(N)/\{\pm \mathbb{I}\}$. The finite modular groups $\Gamma_N$ are obtained by taking the quotient of the modular group with respect to projective principal congruence subgroup of level N:

\begin{equation}
\Gamma_N \equiv \bar\Gamma/\overline{\Gamma}(N).
    \end{equation}

 The generators of $\Gamma_N$ satisfy the relation: $S^2=(ST)^3=T^N=I$. Some other properties of $\Gamma_N$ can be found in ref.\cite{deAdelhartToorop2012}. For particular values of N, the $\Gamma_N$'s are isomorphic to familiar discrete flavor symmetrie groups: $\Gamma_2\simeq S_3$, $\Gamma_3\simeq A_4$, $\Gamma_4\simeq S_4$ and $\Gamma_5\simeq A_5$. In the present work, we focus on the finite modular group $\Gamma_N$ of level N=3 ($\Gamma_3\simeq A_4$).

Now we define the modular forms $f(\tau)$ of weight $2k$, which are the holomorphic functions of $\tau$ and transform under $\Gamma(N)$ as,
\begin{equation}
  f(\tau)\rightarrow  f(\gamma \tau)=(c\tau+d)^{2k}f(\tau). 
\end{equation} The modular forms of weight 2k associated with the principal congruence subgroup $\Gamma(N)$ form a linear space $M_{2k}(\Gamma(N))$ of finite dimension $d_{2k}(\Gamma(N))$ \cite{Feruglio:2017spp,Ding:2024xyz}.

\subsection{Modular invariant supersymmetric theory}
\indent We now briefly outline the modular-invariant supersymmetric framework \cite{Ferrara:1989wa,Ferrara:1989yp}, within which the present study of modular $A_4$ symmetry is carried out. In the framework of N=1 global supersymmetry, the most general supersymmetric action can be expressed in terms of the Kähler potential $K(\Phi,\bar{\Phi},\tau,\bar\tau)$ and the superpotential $W(\Phi,\tau)$ as

\begin{equation}
  S=\int d^4 x d^2\theta d^2\bar{\theta} K(\Phi,\bar{\Phi},\tau,\bar\tau)
+
\int d^4 x d^2\theta W(\Phi,\tau)
+\text{h.c.}
\end{equation}

Here, $\Phi$ denotes the chiral superfields and stands for all the chiral supermultiplets of the theory. The chiral supermultiplets are in general separated into various sectors $\phi^I$. The Kähler potential governs the kinetic structure of the fields, whereas the superpotential contains the interaction terms relevant for fermion masses and flavor mixing. 
In the modular-invariant supersymmetric theory, the action $S$ should be invariant under modular transformations. This implies the invariance of both the superpotential $W(\Phi,\tau)$ and the Kähler potential
$K(\Phi,\bar{\Phi},\tau,\bar{\tau})$ under modular transformation. The superpotential $W(\Phi,\tau)$ can be expressed in power series of supermultiplets $\phi^I$ \cite{Feruglio:2017spp}:
\begin{equation}
    W(\Phi,\tau)=Y_{{I_1}...{I_n}}(\tau)\phi^{I_1}...\phi^{I_n},
\end{equation}
where $Y_{{I_1}...{I_n}}(\tau)$ are the Yukawa couplings, which are the functions of the modulus $\tau$ and  are treated as modular forms. Under a finite modular group $\Gamma_N$, the modulus $\tau$ and the chiral supermultiplets
transform as
\begin{equation}
    \tau \rightarrow \gamma\tau
    =\frac{a\tau+b}{c\tau+d},
    \qquad
    \phi^I \rightarrow
    (c\tau+d)^{-k_I}
    \rho^I(\gamma)\phi^I,
\end{equation}
where $k_I$ denotes the modular weight of $\phi^I$ and
$\rho^I(\gamma)$ is the corresponding representation of $\Gamma_N$. The Yukawa couplings, being modular forms, also transform according to the
representations of $\Gamma_N$ and carry a definite modular weight $k$:
\begin{equation}
    Y(\tau)\rightarrow
    (c\tau+d)^{k}\rho(\gamma)Y(\tau).
    \label{yukawa}
\end{equation}
For each term in the superpotential to remain invariant, there exists two important conditions that should be satisfied:

1. The modular weight $k$ of $Y(\tau)$ should balance the total modular weight of the $n$-th order product of chiral supermultiplets $\phi^{I_1}\cdots\phi^{I_n}$:
\begin{equation}
    k = k_{I_1}+...+k_{I_n}.
\end{equation}

2. The direct product of the representations of each term appearing in $W(\Phi,\tau)$, i.e., $\rho\times\rho^{I_1}\times...\times\rho^{I_n}$  contains an invariant singlet of the group $\Gamma_N$.
      
\subsection{Models based on \texorpdfstring{$\Gamma_3\simeq A_4$}{Gamma3 ≅ A4}}
\indent The present work is based on the finite modular group of level three, denoted by $\Gamma_3$. As discussed earlier, $\Gamma_3$ is defined by the quotient $\Gamma_3 \equiv \bar{\Gamma}/\bar{\Gamma}(3)$,
where $\bar{\Gamma}(3)$ is the projective principal congruence subgroup of level three. The group $\Gamma_3$ is finite and isomorphic to the alternating group
$A_4$, the group of even permutations of four objects. The group $A_4$ has 12 elements and four irreducible representations, namely
three singlets $1$, $1^\prime$, $1^{\prime\prime}$ and one triplet $3$. In terms of generators, $A_4$ can be defined by two elements $S$ and $T$
satisfying the relations $S^2 = T^3 = (ST)^3 = \mathbb{I}$.
 In the singlet representations, the generators $S$ and $T$
are given by
\begin{align}
1 \; : \;& S = 1, \qquad T = 1, \\
1^\prime \; : \;& S = 1, \qquad T = \omega^2, \\
1^{\prime\prime} \; : \;& S = 1, \qquad T = \omega.
\end{align}
In the three-dimensional irreducible representation, the generators are given by
\begin{equation}
\rho(S) =
\frac{1}{3}
\begin{pmatrix}
-1 & 2 & 2 \\
 2 & -1 & 2 \\
 2 & 2 & -1
\end{pmatrix},
\qquad
\rho(T) =
\begin{pmatrix}
1 & 0 & 0 \\
0 & \omega & 0 \\
0 & 0 & \omega^2
\end{pmatrix},
\end{equation}
where $\omega = e^{2\pi i/3}$ satisfies $\omega^3 = 1$.
In the modular-invariant framework, modular forms of level three transform as representations of $A_4$. Under a modular transformation $\gamma \in \Gamma_3$,
a modular form $Y(\tau)$ of weight $k$ transforms as the eq. (\ref{yukawa}).  The multiplication rule of the irreducible representations of $A_4$ is given by \cite{Altarelli:2006kg}
\begin{align}
3 \otimes 3 &= 1 \oplus 1^\prime \oplus 1^{\prime\prime} \oplus 3 \oplus 3 .
\label{eq}
\end{align}
If $a = (a_1, a_2, a_3)$ and $b = (b_1, b_2, b_3)$ denote two triplet representations of $A_4$, the tensor product $3 \otimes 3$ decomposes into irreducible representations as follows:
\begin{equation}
 (ab)_1 =
a_1 b_1 + a_2 b_3 + a_3 b_2 ,    
\end{equation}
\begin{equation}
    (ab)_{1^\prime} =
a_3 b_3 + a_1 b_2 + a_2 b_1 ,
\end{equation}
\begin{equation}
    (ab)_{1^{\prime\prime}} =
a_2 b_2 + a_1 b_3 + a_3 b_1 ,
\end{equation}
\begin{equation}
    (ab)_{3_S} =
\left(
2 a_1 b_1 - a_2 b_3 - a_3 b_2,\;
2 a_3 b_3 - a_1 b_2 - a_2 b_1,\;
2 a_2 b_2 - a_1 b_3 - a_3 b_1
\right),
\end{equation}
    \begin{equation}
    (ab)_{3_A} =
\left(
a_2 b_3 - a_3 b_2,\;
a_1 b_2 - a_2 b_1,\;
a_3 b_1 - a_1 b_3
\right).
\end{equation}
The linear space formed by the modular forms of even integral weight $k$ and level $N=3$ is finite
dimensional, with dimension $k+1$. Modular forms of level three can be
systematically constructed using the Dedekind eta function, defined as \cite{Feruglio:2017spp}
\begin{equation}
\eta(\tau) = q^{1/24}\prod_{n=1}^{\infty}(1-q^n),
\qquad q = e^{2\pi i \tau}.
\end{equation}
The Dedekind eta function satisfies the transformation properties
\begin{equation}
\eta(\tau+1) = e^{i\pi/12}\eta(\tau),
\qquad
\eta(-1/\tau) = \sqrt{-i\tau}\,\eta(\tau).
\end{equation}

At weight two and level three, there exist exactly three linearly independent
modular forms. These modular forms, denoted by $Y_i(\tau)$ $(i=1,2,3)$, can be
arranged into a vector
\begin{equation}
Y^{(2)}_3(\tau) =
\begin{pmatrix}
Y_1(\tau) \\
Y_2(\tau) \\
Y_3(\tau)
\end{pmatrix},
\end{equation}
which transforms as a triplet representation of the finite modular group
$\Gamma_3 \simeq A_4$.
The explicit expressions for the weight-2 modular forms in terms of the
Dedekind eta function and its logarithmic derivative are given by
\begin{align}
Y_1(\tau) &=
\frac{i}{2\pi}
\left[
\frac{\eta'(\tau/3)}{\eta(\tau/3)} +
\frac{\eta'((\tau+1)/3)}{\eta((\tau+1)/3)} +
\frac{\eta'((\tau+2)/3)}{\eta((\tau+2)/3)}
- 27\frac{\eta'(3\tau)}{\eta(3\tau)}
\right], \\
Y_2(\tau) &=
-\frac{i}{\pi}
\left[
\frac{\eta'(\tau/3)}{\eta(\tau/3)} +
\omega^2\frac{\eta'((\tau+1)/3)}{\eta((\tau+1)/3)} +
\omega\frac{\eta'((\tau+2)/3)}{\eta((\tau+2)/3)}
\right], \\
Y_3(\tau) &=
-\frac{i}{\pi}
\left[
\frac{\eta'(\tau/3)}{\eta(\tau/3)} +
\omega\frac{\eta'((\tau+1)/3)}{\eta((\tau+1)/3)} +
\omega^2\frac{\eta'((\tau+2)/3)}{\eta((\tau+2)/3)}
\right].
\end{align}
The $q$-expansions of the triplet modular forms are given by \cite{Franc:2016}
\begin{equation}
Y^{(2)}_3 =
\begin{pmatrix}
1 + 12q + 36q^2 + 12q^3 + 84q^4 + 72q^5 + \cdots \\
-6q^{1/3}(1 + 7q + 8q^2 + 18q^3 + 14q^4 + \cdots) \\
-18q^{2/3}(1 + 2q + 5q^2 + 4q^3 + 8q^4 + \cdots)
\end{pmatrix}.
\end{equation}
These modular forms satisfy a constraint:
\begin{equation}
\left(Y^{(2)}_3 Y^{(2)}_3\right)_{1^{\prime\prime}}
\equiv
Y_2^2 + 2Y_1Y_3 = 0.
\end{equation}

Modular forms of higher weights ($k>2$) can be constructed from tensor products of the
weight-2 triplet $Y^{(2)}_3$. By using eq. \eqref{eq}
one obtains five independent modular forms of weight $k=4$. The singlet modular forms of weight four are
\begin{align}
Y^{(4)}_1 &= Y_1^2 + 2Y_2Y_3, \\
Y^{(4)}_{1^\prime} &= Y_3^2 + 2Y_1Y_2,
\end{align}
while the triplet modular form of weight $k=4$ is given by
\begin{equation}
Y^{(4)}_3 =
\begin{pmatrix}
Y_1^2 - Y_2Y_3 \\
Y_3^2 - Y_1Y_2 \\
Y_2^2 - Y_1Y_3
\end{pmatrix}.
\end{equation}
The singlet modular form of weight $k=6$ is given by
\begin{equation}
Y^{(6)}_1
=
(Y_1)^3 + (Y_2)^3 + (Y_3)^3
- 3\,Y_1 Y_2 Y_3 .
\end{equation}
In addition, two independent triplet modular forms of weight $k=6$ can be written
as
\begin{align}
Y^{(6)}_{3,1} &=
\left( (Y_1)^2 + 2 Y_2 Y_3 \right)
\begin{pmatrix}
Y_1 \\
Y_2 \\
Y_3
\end{pmatrix}, \\
Y^{(6)}_{3,2} &=
\left( (Y_3)^2 + 2 Y_1 Y_2 \right)
\begin{pmatrix}
Y_3 \\
Y_1 \\
Y_2
\end{pmatrix}.
\end{align}
At weight $k=8$, the modular forms can be constructed from products of the
weight $k=4$ modular forms derived earlier. The singlet modular forms of weight eight
are given by
\begin{align}
Y^{(8)}_1 &=
\left( Y_1^2 + 2 Y_2 Y_3 \right)^2, \\
Y^{(8)}_{1^\prime} &=
\left( Y_1^2 + 2 Y_2 Y_3 \right)
\left( Y_3^2 + 2 Y_1 Y_2 \right), \\
Y^{(8)}_{1^{\prime\prime}} &=
\left( Y_3^2 + 2 Y_1 Y_2 \right)^2 .
\end{align}
In addition, two independent triplet modular forms of weight $k=8$ can be
constructed as
\begin{align}
Y^{(8)}_{3,1} &=
\left( Y_1^2 + 2 Y_2 Y_3 \right)
\begin{pmatrix}
Y_1^2 - Y_2 Y_3 \\
Y_3^2 - Y_1 Y_2 \\
Y_2^2 - Y_1 Y_3
\end{pmatrix}, \\
Y^{(8)}_{3,2} &=
\left( Y_3^2 + 2 Y_1 Y_2 \right)
\begin{pmatrix}
Y_2^2 - Y_1 Y_3 \\
Y_1^2 - Y_2 Y_3 \\
Y_3^2 - Y_1 Y_2
\end{pmatrix}.
\end{align}

These higher-weight modular forms play an important role in the construction of mass matrices in the lepton sector.

\section{One-zero texture and the minimal seesaw}

\indent In the flavor basis, where the charged-lepton mass matrix is diagonal, the effective Majorana neutrino mass matrix $M_\nu$ contains the complete information about neutrino masses, lepton flavor mixing, and CP violation. Since $M_\nu$ is a complex symmetric $3\times3$ matrix, it contains six independent complex entries. The structure of these entries plays an important role in understanding the origin of neutrino masses and the underlying flavor dynamics. A useful approach for reducing the number of free parameters in the neutrino sector is to impose texture zeros in $M_\nu$. Such zeros may arise from underlying symmetries and can lead to non-trivial relations among neutrino masses, mixing angles, and CP-violating phases. Among the possible texture-zero structures, one-zero textures correspond to the case where exactly one independent element of the Majorana neutrino mass matrix vanishes~\cite{Lashin:2012bb,Gautam:2015kya}. In the flavor basis, the six possible one-zero texture structures are shown in Table~\ref{tab:placeholder}, where the symbol `$\times$' denotes a non-vanishing matrix element. Previous phenomenological studies \cite{Merle:2006du} have shown that one-zero textures provide predictive relations among neutrino observables and remain compatible with current neutrino oscillation data under suitable conditions. Furthermore, they offer an attractive framework for connecting low-energy neutrino phenomenology with underlying flavor symmetries.

\begin{table}
    \centering
    \renewcommand{\arraystretch}{1.5}
    \begin{tabular}{ccc}
       $G_1:
\begin{pmatrix}
0 & \times & \times \\
\times & \times & \times \\
\times & \times & \times\\
\end{pmatrix}$, 
 &
$G_2:
\begin{pmatrix}
\times & \times & \times \\
\times & 0 & \times \\
\times & \times & \times \\
\end{pmatrix}$,
 & 
$G_3:
\begin{pmatrix}
\times & \times & \times \\
\times & \times & \times\\
\times & \times & 0 \\
\end{pmatrix}$, \\

 $G_4:
\begin{pmatrix}
\times & 0 & \times \\
0 & \times & \times \\
\times & \times & \times \\
\end{pmatrix}$,
 & 
$G_5:
\begin{pmatrix}
\times & \times & 0 \\
\times & \times & \times \\
0 & \times & \times \\
\end{pmatrix}$,
 & 
$G_6:
\begin{pmatrix}
\times & \times & \times \\
\times & \times & 0 \\
\times & 0 & \times \\
\end{pmatrix}$. \\
\end{tabular}
    \caption{The six independent one-zero texture patterns of the effective Majorana neutrino mass matrix $M_\nu$ in the flavor basis \cite{Gautam:2015kya}.}
    \label{tab:placeholder}
\end{table}

The effective Majorana neutrino mass matrix $M_\nu$ in the present work is realized through the minimal Type-I seesaw mechanism. In the conventional seesaw framework, three heavy right-handed neutrinos are introduced. However, it has been shown that a minimal realization containing only two right-handed neutrinos is sufficient to account for the observed pattern of neutrino masses and mixing. This framework is commonly referred to as the minimal seesaw model~\cite{King2000,King2002,Frampton:2002qc,Xing:2021zha}.
After electroweak symmetry breaking, the neutrino Dirac mass matrix $M_D$ is generated through Yukawa interactions between the lepton doublets, the Higgs field and the right-handed neutrinos, while the Majorana mass matrix $M_R$ originates from the heavy right-handed neutrino sector. In the minimal seesaw
framework, $M_D$ is a $3\times2$ matrix and $M_R$ is a $2\times2$
symmetric matrix. Working in a basis in which the right-handed Majorana
mass matrix is diagonal, we write
\begin{equation}
M_D=
\begin{pmatrix}
a_1 & b_1\\
a_2 & b_2\\
a_3 & b_3
\end{pmatrix},
\qquad
M_R=
\begin{pmatrix}
M_1 & 0\\
0 & M_2
\end{pmatrix},
\label{md}
\end{equation}
where $a_i$ and $b_i$ $(i=1,2,3)$ denote the entries of the Dirac mass matrix and $M_1$ and $M_2$ are the masses of the two heavy right-handed neutrinos. Integrating out the heavy right-handed neutrino states leads to the effective mass matrix of the light neutrinos through the Type-I seesaw relation
\begin{equation}
M_\nu=-M_D M_R^{-1}M_D^T.
\label{seesaw}
\end{equation}
Using Eq. (\ref{md}), the effective light-neutrino mass matrix takes the form
\begin{equation}
M_\nu
=
-
\begin{pmatrix}
\displaystyle
\frac{a_1^2}{M_1}+\frac{b_1^2}{M_2}
&
\displaystyle
\frac{a_1a_2}{M_1}+\frac{b_1b_2}{M_2}
&
\displaystyle
\frac{a_1a_3}{M_1}+\frac{b_1b_3}{M_2}
\\[3mm]
\displaystyle
\frac{a_1a_2}{M_1}+\frac{b_1b_2}{M_2}
&
\displaystyle
\frac{a_2^2}{M_1}+\frac{b_2^2}{M_2}
&
\displaystyle
\frac{a_2a_3}{M_1}+\frac{b_2b_3}{M_2}
\\[3mm]
\displaystyle
\frac{a_1a_3}{M_1}+\frac{b_1b_3}{M_2}
&
\displaystyle
\frac{a_2a_3}{M_1}+\frac{b_2b_3}{M_2}
&
\displaystyle
\frac{a_3^2}{M_1}+\frac{b_3^2}{M_2}
\end{pmatrix}.
\end{equation}

An important feature of the minimal seesaw framework is that only two heavy right-handed neutrinos participate in neutrino mass generation. Consequently, the rank of the effective neutrino mass matrix is at most two, which implies $\det(M_\nu)=0$. Therefore, one of the three light neutrinos remains massless at tree level~\cite{Xing:2021zha}. Depending on the neutrino mass order, this corresponds to either

\begin{equation}
m_1=0
\qquad \text{(Normal Order)}
\qquad
\text{or}\qquad
m_3=0
\qquad \text{(Inverted Order)}.
\end{equation}

The reduced number of parameters in the minimal seesaw framework significantly enhances the predictive power of the model. When combined with modular flavor symmetry, the allowed Yukawa couplings and mass terms become highly constrained, leading naturally to specific texture structures in the effective neutrino mass matrix. In the following section, we show how the modular $A_4$ symmetry within the minimal seesaw framework can be employed to realize one-zero texture Majorana neutrino mass matrices.
\section{Realization of one-zero textures in modular \texorpdfstring{$A_4$ invariant model}{A4}}

\indent In this section, we construct the lepton mass model within a modular invariant $N=1$  supersymmetric framework subject to the modular group $\Gamma_3 \equiv A_4$. The model provides a framework for generating both charged-lepton and neutrino masses and thus describes the structure of lepton flavor mixing. We employ minimal type I seesaw to realize light neutrino masses. The matter superfield content consists of the left handed lepton doublets $L$, the right-handed charged-lepton superfields $E^c$ and  the right-handed neutrino superfields $N^c$, along with the Higgs doublets $H_d$ and $H_u$. Each matter superfield is assigned a definite representation of the finite modular group $A_4$ along with a definite modular weight $k$. These assignments determine the allowed interactions in the lepton sector. Yukawa couplings are promoted to modular forms, which are functions of the complex modulus $\tau$. The vacuum expectation value of $\tau$ acts as the source of flavor symmetry breaking in modular invariant framework. In the present construction, we have taken the transformation of the modular forms as various singlet representation of $A_4$, i.e., $1$, $1^\prime$ and $1^{\prime\prime}$ depending on the required interaction. We employ higher order modular forms with weight $k\geq4$. These modular forms  provide the necessary building blocks for constructing the charged-lepton, Dirac-neutrino, and right-handed Majorana-neutrino sectors. The transformation properties of the higher-weight modular forms used in the present analysis are listed in Table~\ref{tab:mod}.
  
    \begin{table}
         \centering
        \renewcommand{\arraystretch}{1.5}
        \begin{tabular}{c|c|c|c|c|c|c|c|c}
               $Y^n_m$ & $Y^4_1$ & $Y^4_{1^\prime}$ & $Y_1^6$ & $Y_1^8$ & $Y_{1^\prime}^8$ & $Y_{1^{\prime\prime}}^8$ & $Y_1^{10}$ & $Y_{1^\prime}^{10}$\\
               \hline
               $A_4$ & 1 & $1^\prime$ & 1 & 1 & $1^\prime$ & $1^{\prime\prime}$ & 1 & $1^\prime$ \\
               \hline
               $-k_I$ & 4 & 4 & 6 & 8 & 8 & 8 & 10 & 10\\ 
               \hline
        \end{tabular}
        \caption{Transformation properties of higher order Yukawa couplings under$A_4$ modular symmetry.}
        \label{tab:mod}
        \end{table}

\indent The lepton mass generation is described through the charged-lepton sector and the neutrino sector. The flavor structures of both sectors are determined by the modular forms and the $A_4$ assignments of the matter superfields. Each term appearing in the superpotential must satisfy the requirements of modular invariance: the total modular weight of each allowed term in the superpotential must vanish and the product of the $A_4$ representations must contain an invariant singlet. For the charged-lepton sector, the assignments are chosen such that the charged-lepton mass matrix remains diagonal. Consequently, the observed lepton mixing originates entirely from the neutrino sector. For the neutrino sector, we employ the minimal Type-I seesaw mechanism with two right-handed neutrino superfields $N_1^c$ and $N_2^c$. After electroweak symmetry breaking, the Dirac neutrino mass matrix $M_D$ and the right-handed Majorana mass matrix $M_R$ are generated through the corresponding superpotential interactions. The light-neutrino Majorana mass matrix is subsequently obtained via the minimal Type-I seesaw mechanism, giving rise to the desired one-zero texture structures. Different one-zero texture structures can be realized depending on the choice of modular-weight assignments and field content. For the textures $G_1$, $G_2$ and $G_3$, the light neutrino mass matrices with desired texture-zero conditions are realized solely from the vacuum expectation value of the modular forms without introducing additional flavon fields. In these cases, the texture-zero conditions are not enforced directly by the symmetry; rather, they arise from cancellations among the parameters of the obtained neutrino mass matrices. In contrast, the realization of $G_4$, $G_5$ and $G_6$ requires the introduction of an additional flavon field whose vacuum expectation value modifies the structure of the neutrino mass matrices, thereby enabling the direct realization of the corresponding one-zero texture structures. In the following subsections, we present explicit realizations of all six one-zero texture structures.

\subsection{Texture \texorpdfstring{$G_1$: $M_{ee}=0$}{G1: Mee=0}}
 We first investigate the realization of the texture-zero mass matrix of light Majorana neutrinos with $M_{ee}=0$. The field content of the model and their transformation properties under $A_4$, $SU(2)_L$ and the corresponding modular weights are summarized in Table~\ref{tab:fields1}. The three left-handed lepton doublets $L_e$, $L_\mu$ and $L_\tau$ are assigned to the singlet representations $1$, $1^\prime$ and $1^{\prime\prime}$ of $A_4$ respectively, each carrying modular weight -4. The right-handed charged lepton fields $e_R^c$, $\mu_R^c$ and $\tau_R^c$ transform as $1$, $1^{\prime\prime}$ and $1^\prime$ under $A_4$, with modular weight -2. However, the Higgs doublets $H_u$ and $H_d$ transform as trivial
singlets under $A_4$ and carry zero modular weight.
 Upon electroweak symmetry breaking, the neutral components of the Higgs doublets $H_u$ and $H_d$ acquire the vacuum expectation values given by $<H_u>= \displaystyle\frac{v_u}{\sqrt{2}}$ and $<H_d>=\displaystyle\frac{v_d}{\sqrt{2}}$ with $v_H=\sqrt{v_u^2+v_d^2}$. In order to construct modular-invariant superpotential terms, we employ modular forms $Y_m^n$ of modular weights $n=4,6,8$, transforming as singlets under $A_4$, as listed in Table~\ref{tab:mod}. These assignments play a crucial role in obtaining the light neutrino one-zero texture mass matrix of type $G_1$ through the minimal Type-I seesaw mechanism.

\begin{table}[]
        \centering
        \renewcommand{\arraystretch}{1.5}
        \begin{tabular}{c|c|c|c|c|c|c|c|c|c|c}
        \hline
        Symmetry & $L_e$ & $L_\mu$ & $L_\tau$ & $e^c_R$ & $\mu^c_R$ & $\tau_R^c$ & $N^c_1$ & $N^c_2$ & $H_d$ & $H_u$ \\
        \hline
        $SU(2)_L$ & 2 & 2 & 2 & 1 &  1 & 1 & 1 & 1 & 2 & 2 \\
        \hline
        $U(1)_Y$ & -1/2 & -1/2 & -1/2 & 1 & 1 & 1 & 0 & 0 & -1/2 & 1/2\\
        \hline
        $A_4$ & 1 & $1^\prime$ & $1^{\prime\prime}$ & 1 & $1^{\prime\prime}$ & $1^{\prime}$ & $1^{\prime\prime}$ & 1 & 1 & 1 \\
        \hline
        $-k_I$ & -4 & -4 & -4 & -2 & -2 & -2 & -4 & -2 & 0 & 0 \\
        \hline
        \end{tabular}
        \caption{Field content of the model and their transformation properties under relevant gauge groups for realization of texture $G_1$.} 
        \label{tab:fields1}
        \end{table}

We now construct the superpotential by imposing both $A_4$ modular invariance and Standard Model gauge invariance. The resulting superpotential for the charged-lepton sector is given by

\begin{equation}
        W_l=\alpha_1(L_eH_de^c_RY_1^6)+\alpha_2(L_\mu H_d\mu^c_RY_1^6)+\alpha_3(L_\tau H_d\tau^c_RY_1^6)
\end{equation}
where $\alpha_i$ $(i=1,2,3)$ are coupling constants. After electroweak symmetry breaking this leads to diagonal charged lepton mass matrix 

\begin{equation}
    M_l=\frac{v_d}{\sqrt{2}}Y_1^6\begin{bmatrix}
        \alpha_1 & 0 & 0\\
        0 &  \alpha_2  & 0\\
        0 & 0 &  \alpha_3 \\
     \end{bmatrix}.
     \label{G1c}
\end{equation}

 We now turn to the neutrino sector, where light Majorana neutrino masses are generated through the minimal Type-I seesaw mechanism. For this purpose, we introduce two heavy right-handed neutrino superfields, \(N^c_1\) and \(N^c_2\), transforming as the singlet representation \(1^{\prime\prime}\) and \(1\) of \(A_4\) respectively, with modular weights \(-4\) and \(-2\). The relevant superpotential for the neutrino sector takes the form
\begin{equation}
\begin{aligned}
W_\nu =\;&
g_1 \left(L_e H_u N_1^c Y_{1^\prime}^8\right)
+ g_2 \left(L_e H_u N_2^c Y_1^6\right)
+ g_3 \left(L_\mu H_u N_1^c Y_{1}^8\right) \\
&+g_4(L_\tau H_u N_1^c Y_{1^{\prime\prime}}^8)+ 
\left (\Lambda_1
N_1^c N_1^c Y_{1^{\prime\prime}}^8
+\Lambda_2 N_2^c N_2^c Y_1^4
\right),
\end{aligned}
\end{equation}
where  $g_i$ (i = 1, 2, 3, 4) are coupling constants. The corresponding Dirac and Majorana mass matrices can be written as

\begin{equation}
    M_D=\frac{v_u}{\sqrt{2}}\begin{bmatrix}
           g_1Y_{1^\prime}^8 & g_2Y_1^6\\
           g_3Y_1^8 & 0\\
            g_4Y_{1^{\prime\prime}}^8 & 0\\
     \end{bmatrix}\equiv \begin{bmatrix}
         g_1^\prime & g_2^\prime\\
         g_3^\prime & 0\\
         g_4^\prime & 0\\
     \end{bmatrix},
\end{equation}
\begin{equation}
    M_R=\begin{bmatrix}
      \Lambda_1 Y_{1^{\prime\prime}}^8 & 0\\
     0 &  \Lambda_2 Y_1^4\\
    \end{bmatrix}\equiv \begin{bmatrix}
        M_1 &0\\
        0 & M_2\\
    \end{bmatrix}.
\end{equation}

This minimal field content leads to one massless light neutrino at tree level. The structure of the Dirac and Majorana mass terms is strongly constrained by the modular symmetry and the chosen modular weights. The neutrino mass matrix $M_\nu$, derived from the Eq. \eqref{seesaw}, is given by

\begin{equation}
   M_\nu=-M_DM_R^{-1}M^T_D \label{eq:typeI_seesaw}
    =\begin{bmatrix}
     \frac{g_{1^\prime}^2}{M_1}+\frac{{g_2^\prime}^2}{M_2} & \frac{g^\prime_1g^\prime_3}{M_1} &  \frac{g^\prime_1g^\prime_4}{M_1} \\
    \frac{g^\prime_1g^\prime_3}{M_1} & \frac{(g^\prime_3)^2}{M_1} & \frac{g^\prime_3g^\prime_4}{M_1}\\
     \frac{g^\prime_1g^\prime_4}{M_1} &\frac{g^\prime_3g^\prime_4}{M_1} & \frac{(g^\prime_4)^2}{M_1}\\
   \end{bmatrix}.
   \end{equation}
To realize the $G_1$ texture, we impose the condition:
\begin{equation}
\frac{{g^\prime_1}^2}{M_1}=-\frac{{g^\prime_2}^2}{M_2},
\end{equation}
such that the light neutrino mass matrix in Eq. \ref{eq:typeI_seesaw} becomes \begin{equation}
  M_\nu=\begin{bmatrix}
    0 & \frac{g^\prime_1g^\prime_3}{M_1} &  \frac{g^\prime_1g^\prime_4}{M_1} \\
    \frac{g^\prime_1g^\prime_3}{M_1} & \frac{(g^\prime_3)^2}{M_1} & \frac{g^\prime_3g^\prime_4}{M_1}\\
     \frac{g^\prime_1g^\prime_4}{M_1} &\frac{g^\prime_3g^\prime_4}{M_1} & \frac{(g^\prime_4)^2}{M_1}\\
   \end{bmatrix}. 
\end{equation}

\subsection{Texture \texorpdfstring{$G_2$: $M_{\mu\mu}=0$}{G2: Mmumu=0}}
\indent The realization of the $G_2$ texture follows the same modular $A_4$ framework discussed in the previous subsection but with little modification. In the charged-lepton sector, the $A_4$ representation of $L_\mu$ and $L_\tau$, as well as of $\mu_R^c$ and $\tau^c_R$, are interchanged  compared with the assignments used in the realization of the $G_1$ texture. However the modular weights of the lepton doublets remain same. Again the assignments of the right-handed neutrinos are assigned as $N_1^c\sim 1^\prime$ and $N_2^c\sim 1^{\prime\prime}$ under $A_4$ symmetry with modular weights -2 and -4 respectively. The complete field assignments are summarized in Table~\ref{tab:fields2}.

\begin{table}[]
        \centering
        \renewcommand{\arraystretch}{1.2}
        \begin{tabular}{c|c|c|c|c|c|c|c|c|c|c}
        \hline
        Symmetry & $L_e$ & $L_\mu$ & $L_\tau$ & $e^c_R$ & $\mu^c_R$ & $\tau_R^c$ & $N^c_1$ & $N^c_2$ & $H_d$ & $H_u$ \\
        \hline
        $SU(2)_L$ & 2 & 2 & 2 & 1 &  1 & 1 & 1 & 1 & 2 & 2 \\
        \hline
        $U(1)_Y$ & -1/2 & -1/2 & -1/2 & 1 & 1 & 1 & 0 & 0 & -1/2 & 1/2\\
        \hline
        $A_4$ & 1 & $1^{\prime\prime}$ & $1^\prime$ & 1 & $1^\prime$ & $1^{\prime\prime}$ & $1^{\prime}$ & $1^{\prime\prime}$ & 1 & 1 \\
        \hline
        $-k_I$ & -4 & -4 & -4 & -2 & -2 & -2 & -2 & -4 & 0 & 0 \\
        \hline
        \end{tabular}
        \caption{Field content of the model and their transformation properties under relevant gauge groups for realization of texture $G_2$.} 
        \label{tab:fields2}
        \end{table}
Since the charged-lepton sector remains identical to that of the $G_
1$ realization, therefore the mass matrix $M_l$ remains diagonal and is given by Eq. (\ref{G1c}). To realize the \(G_2\) texture, we reconstruct the neutrino-sector superpotential with the corresponding field assignments and modular weights. The resulting neutrino-sector superpotential is given by
\begin{equation}
\begin{aligned}
 W_\nu =\;&
g_1 \left(L_e H_u N_2^c Y_{1^\prime}^8\right)
+ g_2 \left(L_\mu H_u N_1^c Y_{1}^6\right) 
+g_3(L_\mu H_u N_2^c Y_{1^{\prime\prime}}^8)\\ &+ 
 g_4 \left(L_\tau H_u N_1^c Y_{1}^8\right)+
\left (\Lambda_1
N_1^c N_1^c Y_{1^{\prime}}^4
+\Lambda_2 N_2^c N_2^c Y_{1^{\prime\prime}}^8
\right),
\end{aligned}   
\end{equation}
which yeilds, 
\begin{equation}
    M_D=\frac{v_u}{\sqrt{2}}\begin{bmatrix}
           0 & g_1Y_{1^\prime}^8\\
           g_2Y_1^6 & g_3Y_{1^{\prime\prime}}^8\\
            0 & g_4Y_1^8\\
     \end{bmatrix}\equiv \begin{bmatrix}
         0 & g_1^\prime\\
         g_2^\prime & g_3^\prime\\
         0 & g_4^\prime\\
     \end{bmatrix},
\end{equation}
\begin{equation}
    M_R=\begin{bmatrix}
      \Lambda_1 Y_{1^{\prime}}^4 & 0\\
     0 &  \Lambda_2 Y_{1^{\prime\prime}}^8\\
    \end{bmatrix}\equiv \begin{bmatrix}
        M_1 & 0\\
        0 & M_2\\
    \end{bmatrix}.
\end{equation}
Using the Type-I seesaw relation Eq. (\ref{seesaw}),
\begin{equation}
   M_\nu=-M_DM_R^{-1}M^T_D \label{eq:typeI_seesaw_G2}
    =\begin{bmatrix}
     \frac{g_{1^\prime}^2}{M_2} & \frac{g^\prime_1g^\prime_3}{M_2} &  \frac{g^\prime_1g^\prime_4}{M_2} \\
    \frac{g^\prime_1g^\prime_3}{M_2} & \frac{(g_2^\prime)^2}{M_1}+\frac{(g^\prime_3)^2}{M_2} & \frac{g^\prime_3g^\prime_4}{M_2}\\
     \frac{g^\prime_1g^\prime_4}{M_2} &\frac{g^\prime_3g^\prime_4}{M_2} & \frac{(g^\prime_4)^2}{M_2}\\
   \end{bmatrix}.
   \end{equation}
Now the required texture-zero condition is obtained by imposing 
\begin{equation}
\frac{{g^\prime_2}^2}{M_1}=-\frac{{g^\prime_3}^2}{M_2}.
\end{equation}
Consequently, the effective neutrino mass matrix takes the form 
\begin{equation}
  M_\nu=\begin{bmatrix}
     \frac{g_{1^\prime}^2}{M_2} & \frac{g^\prime_1g^\prime_3}{M_2} &  \frac{g^\prime_1g^\prime_4}{M_2} \\
    \frac{g^\prime_1g^\prime_3}{M_2} & 0 & \frac{g^\prime_3g^\prime_4}{M_2}\\
     \frac{g^\prime_1g^\prime_4}{M_2} &\frac{g^\prime_3g^\prime_4}{M_2} & \frac{(g^\prime_4)^2}{M_2}\\
   \end{bmatrix},  
\end{equation}
which corresponds to the one-zero texture $G_2$ with $M_{\mu\mu}=0$.

\subsection{Texture \texorpdfstring{$G_3$: $M_{\tau\tau}=0$}{G3: tautau=0}}
\indent We now turn to the realization of the $G_3$ texture within the same modular \(A_4\) framework. The assignments of the left-handed lepton doublets and right-handed charged-lepton fields are same as those adopted in the $G_1$ realization, while the \(A_4\) representations of the right-handed neutrino fields are modified accordingly, i.e., $N^c_1\sim1$ and $N^c_2\sim 1^\prime$. The modular weights of the fields remain unchanged. As a result, the charged-lepton mass matrix remains diagonal and is given by the Eq. (\ref{G1c}). The field content and the corresponding transformation properties for the \(G_3\) realization are summarized in Table~\ref{tab:fields3}. The suitable assignments of the right-handed neutrinos and modular forms lead to the desired texture structure.

\begin{table}[]
        \centering
        \renewcommand{\arraystretch}{1.2}
        \begin{tabular}{c|c|c|c|c|c|c|c|c|c|c}
        \hline
        Symmetry & $L_e$ & $L_\mu$ & $L_\tau$ & $e^c_R$ & $\mu^c_R$ & $\tau_R^c$ & $N^c_1$ & $N^c_2$ & $H_d$ & $H_u$ \\
        \hline
        $SU(2)_L$ & 2 & 2 & 2 & 1 &  1 & 1 & 1 & 1 & 2 & 2 \\
        \hline
        $U(1)_Y$ & -1/2 & -1/2 & -1/2 & 1 & 1 & 1 & 0 & 0 & -1/2 & 1/2\\
        \hline
        $A_4$ & 1 & $1^\prime$ & $1^{\prime\prime}$ & 1 & $1^{\prime\prime}$ & $1^{\prime}$ & $1$ & $1^{\prime}$ & 1 & 1 \\
        \hline
        $-k_I$ & -4 & -4 & -4 & -2 & -2 & -2 & -4 & -2 & 0 & 0 \\
        \hline
        \end{tabular}
        \caption{Field content of the model and their transformation properties under relevant gauge groups for realization of texture $G_3$.} 
        \label{tab:fields3}
        \end{table}
        Now the corresponding superpotential of the neutrino sector is given by
        \begin{equation}
\begin{aligned}
W_\nu =\;&
g_1 \left(L_e H_u N_1^c Y_{1}^8\right)
+ g_2 \left(L_\mu H_u N_1^c Y_{1^{\prime\prime}}^8\right) 
+g_3(L_\tau H_u N_1^c Y_{1^{\prime}}^8)\\ &+ 
 g_4 \left(L_\tau H_u N_2^c Y_{1}^6\right)+
\left (\Lambda_1
N_1^c N_1^c Y_{1^{\prime}}^8
+\Lambda_2 N_2^c N_2^c Y_{1^{\prime}}^4
\right).
\end{aligned}   
\end{equation}
After electroweak symmetry breaking, the Dirac and Majorana neutrino mass matrices take the form
\begin{equation}
    M_D=\frac{v_u}{\sqrt{2}}\begin{bmatrix}
           g_1Y_{1}^8 & 0\\
           g_2Y_{1^{\prime\prime}}^8 & 0\\
            g_3Y_{1^\prime}^8 & g_4Y_1^6\\
     \end{bmatrix}\equiv \begin{bmatrix}
         g_1^\prime & 0\\
         g_2^\prime & 0\\
         g_3^\prime & g_4^\prime\\
     \end{bmatrix},
\end{equation}
\begin{equation}
    M_R=\begin{bmatrix}
      \Lambda_1 Y_1^8 & 0\\
     0 &  \Lambda_2 Y_{1^{\prime}}^4\\
    \end{bmatrix}\equiv \begin{bmatrix}
        M_1 &0\\
        0 & M_2\\
    \end{bmatrix}.
\end{equation}
Similarly using the Eq. (\ref{seesaw}) the effective light-neutrino mass matrix is obtained as
\begin{equation}
   M_\nu
    =\begin{bmatrix}
     \frac{g_{1^\prime}^2}{M_1} & \frac{g^\prime_1g^\prime_2}{M_1} &  \frac{g^\prime_3g^\prime_1}{M_1} \\
    \frac{g^\prime_1g^\prime_2}{M_1} & \frac{(g^\prime_2)^2}{M_1} & \frac{g^\prime_2g^\prime_3}{M_1}\\
     \frac{g^\prime_3g^\prime_1}{M_1} &\frac{g^\prime_2g^\prime_3}{M_1} & \frac{(g^\prime_3)^2}{M_1}+\frac{(g^\prime_4)^2}{M_2}\\
   \end{bmatrix}.
   \label{G3}
   \end{equation}
  Again to realize the $G_3$ texture we impose the condition  \begin{equation}
    \frac{(g^\prime_3)^2}{M_1}=-\frac{(g^\prime_4)^2}{M_2}.
\end{equation}
Now the Eq. (\ref{G3}) reduces to
\begin{equation}
   M_\nu
    =\begin{bmatrix}
     \frac{g_{1^\prime}^2}{M_1} & \frac{g^\prime_1g^\prime_2}{M_1} &  \frac{g^\prime_3g^\prime_1}{M_1} \\
    \frac{g^\prime_1g^\prime_2}{M_1} & \frac{(g^\prime_2)^2}{M_1} & \frac{g^\prime_2g^\prime_3}{M_1}\\
     \frac{g^\prime_3g^\prime_1}{M_1} &\frac{g^\prime_2g^\prime_3}{M_1} & 0\\
   \end{bmatrix}.
   \end{equation}

 \subsection{Texture \texorpdfstring{$G_4$: $M_{e\mu}=M_{\mu e}=0$}{G4: Memu=0}}  
 \indent Unlike the textures $G_1$, $G_2$ and $G_3$ the realization of the off-diagonal texture-zero structure $G_4$ requires an extension of the field content. In particular, we introduce an additional flavon field $\phi$, transforming as a singlet under $A_4$. The breaking of the modular symmetry is contributed by the VEV of the modulus $\tau$ as well as that of the flavon field $\phi$. The presence of this flavon allows the construction of additional modular-invariant interactions that are essential for obtaining a vanishing $(1,2)$ and $(2,1)$ element in the effective neutrino mass matrix. It is important to note that being an $A_4$ singlet, $\phi$ does not require any vacuum-alignment mechanism~\cite{Kashav:2021zir}. 

 The field content and their transformation properties under $SU(2)_L \times U(1)_Y$, $A_4$ and the modular weights are summarized in Table~\ref{tab:G4}.
\begin{table}[]
        \centering
        \renewcommand{\arraystretch}{1.5}
        \begin{tabular}{c|c|c|c|c|c|c|c|c|c|c|c}
        \hline
        Symmetry & $L_e$ & $L_\mu$ & $L_\tau$ & $e^c_R$ & $\mu^c_R$ & $\tau_R^c$ & $N^c_1$ & $N^c_2$ & $H_d$ & $H_u$ & $\phi$ \\
        \hline
        $SU(2)_L$ & 2 & 2 & 2 & 1 &  1 & 1 & 1 & 1 & 2 & 2 & 1\\
        \hline
        $U(1)_Y$ & -1/2 & -1/2 & -1/2 & 1 & 1 & 1 & 0 & 0 & -1/2 & 1/2 & 0\\
        \hline
        $A_4$ & 1 & $1^\prime$ & $1^{\prime\prime}$ & 1 & $1^{\prime\prime}$ & $1^{\prime}$ & 1 & $1^\prime$ & 1 & 1 & 1\\
        \hline
        $-k_I$ & -3 & -3 & -3 & -3 & -3 & -3 & -1 & -1 & 0 & 0 & -2\\
        \hline
        \end{tabular}
        \caption{Field content of the model and their transformation properties under relevant gauge groups for realization of texture $G_4$.} 
        \label{tab:G4}
        \end{table}
The three left-handed lepton doublets and the right-handed charged-lepton singlets retain the same $A_4$ assignments as in the previous realizations of $G_1$ and $G_3$ textures. The right-handed neutrino fields also transform as $N^c\sim1$ and $N^c_2\sim 1^\prime$ with identical modular weights $-1$. The essential new ingredient is the introduction of the flavon field $\phi$, which transforms as a trivial singlet under $A_4$ and carries modular weight $-2$. After acquiring a non-vanishing vacuum expectation value, $\langle \phi \rangle = v_\phi$, the flavon generates additional modular-invariant operators that modify the neutrino mass matrices.

        The charged-lepton sector is constructed in such a way that the charged-lepton mass matrix remains diagonal. The corresponding  superpotential is given by
\begin{equation}
W_l=\alpha_1(L_eH_de^c_RY_1^6)+\alpha_2(L_\mu H_d\mu^c_RY_1^6)+\alpha_3(L_\tau H_d\tau^c_RY_1^6),
\end{equation}
where $\alpha_i$ (i=1,2,3) are coupling constants. After electroweak symmetry breaking, the charged-lepton mass matrix takes the form
\begin{equation}
M_\ell=
\frac{v_d}{\sqrt{2}}Y_1^6
\begin{pmatrix}
\alpha_1 & 0 & 0\\
0 & \alpha_2 & 0\\
0 & 0 & \alpha_3\\
\end{pmatrix}.
\label{diag}
\end{equation}
Therefore, the observed lepton mixing arises entirely from the neutrino sector.
\begin{table}[]
        \centering
        \renewcommand{\arraystretch}{1.5}
        \begin{tabular}{c|c|c|c|c|c|c|c|c|c|c|c}
        \hline
        Symmetry & $L_e$ & $L_\mu$ & $L_\tau$ & $e^c_R$ & $\mu^c_R$ & $\tau_R^c$ & $N^c_1$ & $N^c_2$ & $H_d$ & $H_u$ & $\phi$ \\
        \hline
        $SU(2)_L$ & 2 & 2 & 2 & 1 &  1 & 1 & 1 & 1 & 2 & 2 & 1\\
        \hline
        $U(1)_Y$ & -1/2 & -1/2 & -1/2 & 1 & 1 & 1 & 0 & 0 & -1/2 & 1/2 & 0\\
        \hline
        $A_4$ & 1 & $1^\prime$ & $1^{\prime\prime}$ & 1 & $1^{\prime\prime}$ & $1^{\prime}$ & $1^\prime$ & $1^{\prime\prime}$ & 1 & 1 & 1\\
        \hline
        $-k_I$ & -2 & -2 & -2 & -4 & -4 & -4 & -2 & -2 & 0 & 0 & -4\\
        \hline
        \end{tabular}
        \caption{Field content of the model and their transformation properties under relevant gauge groups for realization of texture $G_5$.} 
        \label{tab:G5}
        \end{table}
In the neutrino sector, the presence of the flavon field $\phi$ allows additional modular-invariant interactions beyond those considered in the previous realizations $G_1$, $G_2$ and $G_3$ textures. The corresponding neutrino-sector superpotential is given by
\begin{equation}
  \begin{aligned}
 W_\nu =\;&
g_1 \left(L_e H_u N_1^c Y_{1}^4\right)
+ g_2 \left(L_\mu H_u N_2^c Y_{1^\prime}^4\right) 
+g_3(L_\tau H_u N_1^c Y_{1^{\prime}}^4)\\ &+ 
 g_4 \left(L_\tau H_u N_2^c Y_{1}^4\right)+
\left (y_{\phi_1}\phi
N_1^c N_1^c Y_{1}^4
+y_{\phi_2}\phi N_2^c N_2^c Y_{1^{\prime}}^4
\right),
\end{aligned}    
\end{equation}
here $y_{\phi_1}$ and \(y_{\phi_2}\) are coupling constants associated with the interaction terms between flavon $\phi$ and the right-handed neutrinos. The corresponding Dirac and Majorana mass matrices are given by
\begin{equation}
    M_D=\frac{v_u}{\sqrt{2}}\begin{bmatrix}
           g_1Y_{1}^4 & 0\\
           0 & g_2Y_{1^{\prime}}^4\\
            g_3Y_{1^\prime}^4 & g_4Y_1^4\\
     \end{bmatrix}\equiv \begin{bmatrix}
         g_1^\prime & 0\\
         0 & g_2^\prime\\
         g_3^\prime & g_4^\prime\\
     \end{bmatrix},
\end{equation}
\begin{equation}
    M_R=\begin{bmatrix}
      y_{\phi_1}v_\phi Y_1^4 & 0\\
     0 &  y_{\phi_2}v_\phi Y_{1^{\prime}}^4\\
    \end{bmatrix}\equiv \begin{bmatrix}
        M_1 & 0\\
        0 & M_2\\
    \end{bmatrix}.
\end{equation}
The light neutrino mass matrix $M_\nu$ derived from the Eq. (\ref{seesaw}) is given by 
\begin{equation}
   M_\nu=-M_DM_R^{-1}M^T_D \label{eq:typeI_seesaw_G4}
    =\begin{bmatrix}
     \frac{g_{1^\prime}^2}{M_1} & 0 &  \frac{g^\prime_3g^\prime_1}{M_1} \\
    0 & \frac{(g_2^\prime)^2}{M_2} & \frac{g^\prime_4g^\prime_2}{M_1}\\
     \frac{g^\prime_3g^\prime_1}{M_1} &\frac{g^\prime_4g^\prime_2}{M_1} & \frac{(g^\prime_3)^2}{M_1}+\frac{(g^\prime_4)^2}{M_2}\\
   \end{bmatrix} 
\end{equation}
which corresponds to the one-zero texture $G_4$ characterized by $M_{e\mu}=M_{\mu e}=0$.

\subsection{Texture \texorpdfstring{$G_5$: $M_{e\tau}=M_{\tau e}=0$}{G5:etau=0}}   
\indent The realization of the $G_5$ texture follows the same flavon-assisted modular $A_4$ framework discussed in the previous subsection. The left-handed lepton doublets and the right-handed charged-lepton singlets retain their usual $A_4$ assignments as $G_4$ with modified modular weights, ensuring a diagonal charged-lepton mass matrix as the Eq. (\ref{diag}). The two right-handed neutrinos transform as $1^\prime$ and $1^{\prime\prime}$ representations of $A_4$ respectively, while carrying identical modular weights -2. Together with the flavon field of modular weight -4, these assignments allow the construction of the modular-invariant operators required for the realization of the $G_5$ texture. The field content and their transformation properties under $SU(2)_L \times U(1)_Y$, $A_4$ and the modular symmetry are summarized in Table~\ref{tab:G5}.

The superpotential of the neutrino sector is given by
 \begin{equation}
  \begin{aligned}
 W_\nu =\;&
g_1 \left(L_e H_u N_2^c Y_{1^\prime}^4\right)
+ g_2 \left(L_\mu H_u N_1^c Y_{1^\prime}^4\right) 
+g_3(L_\mu H_u N_2^c Y_1^4)\\ &+ 
 g_4 \left(L_\tau H_u N_1^c Y_{1}^4\right)+
\left (y_{\phi_1}\phi
N_1^c N_1^c Y_{1^\prime}^8
+y_{\phi_2}\phi N_2^c N_2^c Y_{1^{\prime\prime}}^8
\right).
\end{aligned}    
\end{equation}

After electroweak symmetry breaking, the neutrino mass matrices can be written as
\begin{equation}
    M_D=\frac{v_u}{\sqrt{2}}\begin{bmatrix}
           0 & g_1Y_{1^\prime}^4\\
           g_2Y_{1^{\prime}}^4 &  g_3Y_{1}^4\\
            g_4Y_{1}^4 & 0\\
     \end{bmatrix}\equiv \begin{bmatrix}
         0& g_1^\prime \\
         g_2^\prime & g_3^\prime\\
         g_4^\prime & 0\\
     \end{bmatrix},
\end{equation}
\begin{equation}
    M_R=\begin{bmatrix}
      y_{\phi_1}v_\phi Y_{1^\prime}^8 & 0\\
     0 &  y_{\phi_2}v_\phi Y_{1^{\prime\prime}}^8\\
    \end{bmatrix}\equiv \begin{bmatrix}
        M_1 & 0\\
        0 & M_2\\
    \end{bmatrix}.
\end{equation}
Using the Type-I seesaw relation (\ref{seesaw}) the effective light-neutrino mass matrix is obtained as
  \begin{equation}
   M_\nu=-M_DM_R^{-1}M^T_D \label{eq:typeI_seesaw_G5}
    =\begin{bmatrix}
     \frac{g_{1^\prime}^2}{M_2} & \frac{g^\prime_3g^\prime_1}{M_2} &  0 \\
   \frac{g^\prime_3g^\prime_1}{M_2} & \frac{(g_2^\prime)^2}{M_1}+ \frac{(g_3^\prime)^2}{M_2} & \frac{g^\prime_4g^\prime_2}{M_1}\\
     0 &\frac{g^\prime_4g^\prime_2}{M_1} & \frac{(g^\prime_4)^2}{M_1}\\
   \end{bmatrix}.
\end{equation}   
From the above expression, it is evident that the (1,3) and (3,1) elements vanish identically, which corresponds to the one-zero texture $G_5$ characterized by $M_{e\tau}=M_{\tau e}=0$. Thus, the desired texture is successfully realized within the flavon-assisted modular $A_4$ framework.

\subsection{Texture \texorpdfstring{$G_6$: $M_{\mu\tau}=M_{\tau\mu}=0$}{G6: mutau=0}}
\indent The field content and transformation properties relevant for the realization of the $G_6$ texture are presented in Table~\ref{tab:G6}. Apart from the assignments of the right-handed neutrino fields, all other field contents and their quantum number assignments remain identical to those of the $G_5$ realization. In this construction, the right-handed neutrino fields are assigned to the $1^{\prime\prime}$ and 1 representations of $A_4$, respectively, while the flavon field $\phi$ is singlet and carries modular weight -4. These assignments determine the allowed modular-invariant interactions and lead to a distinct structure of the neutrino mass matrices.

\begin{table}[]
        \centering
        \renewcommand{\arraystretch}{1.5}
        \begin{tabular}{c|c|c|c|c|c|c|c|c|c|c|c}
        \hline
        Symmetry & $L_e$ & $L_\mu$ & $L_\tau$ & $e^c_R$ & $\mu^c_R$ & $\tau_R^c$ & $N^c_1$ & $N^c_2$ & $H_d$ & $H_u$ & $\phi$ \\
        \hline
        $SU(2)_L$ & 2 & 2 & 2 & 1 &  1 & 1 & 1 & 1 & 2 & 2 & 1\\
        \hline
        $U(1)_Y$ & -1/2 & -1/2 & -1/2 & 1 & 1 & 1 & 0 & 0 & -1/2 & 1/2 & 0\\
        \hline
        $A_4$ & 1 & $1^\prime$ & $1^{\prime\prime}$ & 1 & $1^{\prime\prime}$ & $1^{\prime}$ & $1^{\prime\prime}$ & 1 & 1 & 1 & 1\\
        \hline
        $-k_I$ & -2 & -2 & -2 & -4 & -4 & -4 & -2 & -2 & 0 & 0 & -4\\
        \hline
        \end{tabular}
        \caption{Field content of the model and their transformation properties under relevant gauge groups for realization of texture $G_6$.} 
        \label{tab:G6}
        \end{table}

        The charged-lepton mass matrix retains the same diagonal structure obtained previously in the Eq. (\ref{diag}), ensuring that the leptonic mixing originates entirely from the neutrino sector. The corresponding neutrino-sector superpotential of this section is given by

        \begin{equation}
  \begin{aligned}
 W_\nu =\;&
g_1 \left(L_e H_u N_1^c Y_{1^\prime}^4\right)
+ g_2 \left(L_e H_u N_2^c Y_1^4\right) 
+g_3(L_\mu H_u N_1^c Y_1^4)\\ &+ 
 g_4 \left(L_\tau H_u N_2^c Y_{1^\prime}^4\right)+
\left (y_{\phi_1}\phi
N_1^c N_1^c Y_{1^{\prime\prime}}^8
+y_{\phi_2}\phi N_2^c N_2^c Y_{1^{\prime}}^8
\right).
\end{aligned}    
\end{equation}

The resulting Dirac and Majorana neutrino mass matrices are obtained as 
\begin{equation}
    M_D=\frac{v_u}{\sqrt{2}}\begin{bmatrix}
           g_1Y_{1^\prime}^4 & g_2Y_{1}^4\\
           g_3Y_{1}^4 &  0\\
            0 & g_4Y_{1^\prime}^4\\
     \end{bmatrix}\equiv \begin{bmatrix}
         g_1^\prime & g_2^\prime \\
         g_3^\prime & 0\\
         0 & g_4^\prime\\
     \end{bmatrix},
\end{equation}
\begin{equation}
    M_R=\begin{bmatrix}
      y_{\phi_1}v_\phi Y_{1^{\prime\prime}}^8 & 0\\
     0 &  y_{\phi_2}v_\phi Y_{1^{\prime}}^8\\
    \end{bmatrix}\equiv \begin{bmatrix}
        M_1 & 0\\
        0 & M_2\\
    \end{bmatrix}.
\end{equation}
 Now this leads to the effective light-neutrino mass matrix, which is
 \begin{equation}
   M_\nu=-M_DM_R^{-1}M^T_D \label{eq:typeI_seesaw_G6}
    =\begin{bmatrix}
     \frac{g_{1^\prime}^2}{M_1}+\frac{(g_2^\prime)^2}{M_2} & \frac{g^\prime_3g^\prime_1}{M_1} &  \frac{g^\prime_4g^\prime_2}{M_2} \\
   \frac{g^\prime_3g^\prime_1}{M_1} & \frac{(g_3^\prime)^2}{M_1} & 0\\
     \frac{g^\prime_4g^\prime_2}{M_2} &0 & \frac{(g^\prime_4)^2}{M_2}\\
   \end{bmatrix} 
\end{equation}   
which corresponds to the one-zero texture \(G_6\) characterized by \(M_{\mu\tau}=M_{\tau\mu}=0\). Thus, the desired texture is successfully realized within the present framework.

%%%%%%%%%%%%%%%%%%%%%%%%%%5555555
 \section{Numerical analysis}
Having established all the various one-zero texture structures of the neutrino mass matrices within the modular $A
_4$ framework, we now proceed to a detailed numerical analysis of the model. The primary objective of this analysis is to examine whether the realized texture-zero frameworks, based on modular $A_4$ symmetry with a combined minimal Type-I seesaw mechanism, can successfully reproduce the observed neutrino oscillation data. For the analysis, we consider the lepton mixing matrix which is also known as PMNS matrix \cite{PDG:2024}. It is parameterized by three mixing angles $\theta_{12}$, $\theta_{13}$ and $\theta_{23}$ corresponding to solar, reactor and atmospheric mixing, respectively, together with one Dirac CP phase $\delta_{CP}$ and two Majorana CP phases $\rho$ and $\sigma$. The lepton mixing matrix is generally defined as $U = U_\ell^\dagger U_\nu$,
where $U_\ell$ is the unitary matrix that diagonalizes the charged-lepton mass-squared matrix, $U_\ell^\dagger M_\ell^\dagger M_\ell U_\ell
    = \operatorname{diag}(m_e^2,m_\mu^2,m_\tau^2)$,
and $U_\nu$ is the unitary matrix that diagonalizes the light Majorana neutrino mass matrix, $U_\nu^\dagger M_\nu U_\nu^*
    = \operatorname{diag}(m_1,m_2,m_3)$. Since the charged lepton mass matrix is diagonal in our frameworks, the lepton mixing matrices are given directly by
\begin{equation}
U = U_\nu,
\end{equation}
where U is expressed in its standard parameterized form as,
\begin{equation}
U =
\begin{pmatrix}
c_{12}c_{13} & s_{12}c_{13} & s_{13}e^{-i\delta} \\[6pt]
-s_{12}c_{23}-c_{12}s_{13}s_{23}e^{i\delta}
& c_{12}c_{23}-s_{12}s_{13}s_{23}e^{i\delta}
& c_{13}s_{23} \\[6pt]
s_{12}s_{23}-c_{12}s_{13}c_{23}e^{i\delta}
& -c_{12}s_{23}-s_{12}s_{13}c_{23}e^{i\delta}
& c_{13}c_{23}
\end{pmatrix}
\begin{pmatrix}
e^{i\rho} & 0 & 0 \\
0 & e^{i\sigma} & 0 \\
0 & 0 & 1
\end{pmatrix},
\label{pmns}
\end{equation} here $c_{ij}=\cos\theta_{ij}$ and $s_{ij}=\sin\theta_{ij}$, with $ij=12,13,23$. The phases $\rho$ and $\sigma$ are the two Majorana phases. Since the Majorana phases are not relevant to the analysis carried out in this work, we do not consider their contributions. The three lepton mixing angles can be expressed in terms of the elements of the PMNS matrix $U$ as 
\begin{equation}
\sin^2\theta_{13}=|U_{e3}|^2,\qquad
\sin^2\theta_{12}
=\frac{|U_{e2}|^2}{1-|U_{e3}|^2},
\qquad
\sin^2\theta_{23}
=\frac{|U_{\mu 3}|^2}{1-|U_{e3}|^2}.
\end{equation}
 In the minimal seesaw framework, the Dirac mass matrix \(M_D\) and the right-handed Majorana mass matrix \(M_R\) are constructed. The effective light neutrino mass matrix \(M_\nu\) is then obtained using the seesaw relation (\ref{seesaw}). Since \(M_\nu\) is a complex symmetric matrix, the Hermitian matrix \(H=M_\nu^\dagger M_\nu\) is constructed and diagonalized numerically using a unitary matrix \(U\), such that
\begin{equation}
 U^\dagger H U
=\operatorname{diag}(m_1^2,m_2^2,m_3^2),   
\end{equation}
where \(m_1\), \(m_2\), and \(m_3\) are the physical light neutrino masses. The unitary matrix \(U\) is defined in the Eq.(\ref{pmns}). In normal order (NO), the masses of neutrinos are \begin{equation}
m_1=0, m_2=\sqrt{\Delta m^2_{21}}, m_3=\sqrt{\Delta m^2_{31}}
\end{equation}
 and in inverted order, and the masses take the form of
\begin{equation}
 m_3=0, m_1=\sqrt{|\Delta m^2_{31}|}, m_2=\sqrt{m^2_1+|\Delta m_{21}^2|}.   
\end{equation} 
The resulting mass eigenvalues are used to compute the mass-squared differences
\[
\Delta m^2_{21}=m_2^2-m_1^2,\qquad
\Delta m^2_{3\ell}=m_3^2-m_\ell^2,
\]
where \(\ell=1\) for Normal Order (NO) and \(\ell=2\) for Inverted Order (IO). Consequently, \(\Delta m^2_{3\ell}\equiv\Delta m^2_{31}>0\) for NO, whereas \(\Delta m^2_{3\ell}\equiv\Delta m^2_{32}<0\) for IO.

Previous phenomenological studies~\cite{Lashin:2012bb,Gautam:2015kya} showed that all six one-zero textures are compatible with the current oscillation data when the neutrino mass matrix is treated in a model-independent way. In those analyzes, the matrix elements are taken as independent free parameters, subject only to the texture-zero constraint. However, in the present work, the neutrino mass matrices are not arbitrary but are generated within a modular $A_4$ invariant minimal Type-I seesaw framework. Each texture-zero realization is associated with a specific set of effective parameters, namely $g_{1}$, $g_{2}$, $g_{3}$ and $g_{4}$. In addition, the modular forms depend on the complex modulus $\tau$, which is taken to lie in the upper-half complex plane. Therefore, the entries in the effective neutrino mass matrix are strongly correlated through the modular forms, the modulus $\tau$ and the imposed symmetry assignments. As a consequence, the available parameter space is considerably more constrained than in the general phenomenological approach. The purpose of the present numerical analysis is therefore not merely to verify the phenomenological viability of one-zero textures but to determine which of these textures can be successfully realized within the proposed modular framework while remaining consistent with the latest neutrino oscillation data. To assess the phenomenological viability of each structure, all six textures are independently analyzed for both NO and IO scenarios. For each texture, the free parameters were varied over the allowed parameter space and the resulting neutrino masses and mixing observables were compared with the latest NuFIT 6.0 3$\sigma$ ranges. The best-fit values and the corresponding 3 $\sigma$ allowed ranges of the oscillation parameters are summarized in Table~\ref{tab:oscillation} for both normal and inverted mass orders. The numerical analysis is performed using the latest NuFIT 6.0 global-fit results ~\cite{Esteban:2024qsm}.

\begin{table}[]
\centering
\normalsize
\renewcommand{\arraystretch}{1.15}
\setlength{\tabcolsep}{3pt}

\begin{tabular}{c l cc cc}
\hline
& Parameter & \multicolumn{2}{c}{Normal Order (NO)}
& \multicolumn{2}{c}{Inverted Order (IO)} \\
& & Best-fit & $3\sigma$ range & Best-fit & $3\sigma$ range \\
\hline
\multicolumn{6}{c}{\text{Without SK}}\\
\hline
& $\sin^2\theta_{12}$ & 0.307 & 0.275--0.345 & 0.308 & 0.275--0.345 \\
& $\sin^2\theta_{23}$ & 0.561 & 0.430--0.596 & 0.562 & 0.437--0.597 \\
& $\sin^2\theta_{13}$ & 0.02195 & 0.02023--0.02376 & 0.02224 & 0.02053--0.02397 \\
& $\delta~[^\circ]$ & 177 & 96--422 & 285 & 201--348 \\
& $\Delta m^2_{21}~[10^{-5}\,\mathrm{eV}^2]$ & 7.49 & 6.92--8.05 & 7.49 & 6.92--8.05 \\
& $\Delta m^2_{3\ell}~[10^{-3}\,\mathrm{eV}^2]$ & 2.534 & 2.463--2.606 & $-2.510$ & $-2.584$--$-2.438$ \\
\hline
\multicolumn{6}{c}{\text{With SK}}\\
\hline
& $\sin^2\theta_{12}$ & 0.308 & 0.275--0.345 & 0.308 & 0.275--0.345 \\
& $\sin^2\theta_{23}$ & 0.470 & 0.435--0.586 & 0.550 & 0.440--0.584 \\
& $\sin^2\theta_{13}$ & 0.02215 & 0.02030--0.02388 & 0.02231 & 0.02060--0.02409 \\
& $\delta~[^\circ]$ & 212 & 214--364 & 274 & 201--335 \\
& $\Delta m^2_{21}~[10^{-5}\,\mathrm{eV}^2]$ & 7.49 & 6.92--8.05 & 7.49 & 6.92--8.05 \\
& $\Delta m^2_{3\ell}~[10^{-3}\,\mathrm{eV}^2]$ & 2.513 & 2.451--2.578 & $-2.484$ & $-2.547$--$-2.421$ \\
\hline
\end{tabular}

\caption{Best-fit values and $3\sigma$ allowed ranges of neutrino oscillation
parameters for NO and IO from NuFIT 6.0 global
analysis~\cite{Esteban:2024qsm}. Here,
$\Delta m^2_{3\ell}\equiv\Delta m^2_{31}>0$ for NO and
$\Delta m^2_{3\ell}\equiv\Delta m^2_{32}<0$ for IO.}
\label{tab:oscillation}
\end{table}

 We begin by treating the modulus $\tau$ as a free complex parameter,
\begin{equation}
\tau=\mathrm{Re}(\tau)+i\,\mathrm{Im}(\tau),
\end{equation}
and restrict it to the fundamental domain
\begin{equation}
\mathrm{Im}(\tau)>0,\qquad
|\mathrm{Re}(\tau)|\leq\frac{1}{2},\qquad
|\tau|\geq1.
\end{equation}
For every trial value of $\tau$, the required modular forms are evaluated
numerically. For each texture, the free model parameters were varied over the chosen parameter ranges. For $G_1$--$G_6$, the coupling constants $g_i$ (i=1,2,3,4) were varied within $0.01\leq g_i\leq3$, while the heavy mass scales $\Lambda_1$ and $\Lambda_2$ are allowed to vary between $10^{11}$--$10^{15}$ $\mathrm{GeV}$. For $G_4$--$G_6$, the flavon couplings $y_{\phi_1}$ and $y_{\phi_2}$ are also varied within $0.01\leq y_{\phi i}\leq3$. The scale of the VEV $v_\phi$ is taken such that it is consistent with the heavy mass scale $10^{11}$--$10^{15}$ $\mathrm{GeV}$. Throughout the numerical analysis, the electroweak vacuum expectation value was fixed at $v_u=174$ $\mathrm{GeV}$. Within the given ranges of each of the model parameters stated above, the effective mass matrix $M_\nu$ is constructed numerically. The Hermitian matrix H is then diagonalized to obtain the neutrino mass eigenvalues and the lepton mixing parameters. For each set of numerical values of model parameters within the allowed range the mass-squared differences and mixing angles are calculated and compared with the experimental best-fit values. The agreement between the theoretical predictions and experimental results was quantified using a \(\chi^2\) function,
\begin{equation}
\chi^2 =
\sum_i
\left(
\frac{O_i^{\rm th}-O_i^{\rm exp}}
{\sigma_i}
\right)^2,
\end{equation}
where \(O_i^{\rm th}\) denotes the theoretical prediction and \(O_i^{\rm exp}\) represents the corresponding experimental best-fit value. The quantities \(\sigma_i^+\) and \(\sigma_i^-\) denote the upper and lower \(1\sigma\) uncertainties, respectively. Accordingly, \(\sigma_i=\sigma_i^+\) is used when \(O_i^{\rm th}>O_i^{\rm exp}\), while \(\sigma_i=\sigma_i^-\) is used when \(O_i^{\rm th}<O_i^{\rm exp}\). The $\chi^2$ minimization is performed using the Differential Evolution algorithm \cite{StornPrice1997}, as implemented in the SciPy optimization package \cite{Virtanen2020}. This global optimization method is employed to explore the allowed parameter space and identify parameter combinations that minimize $\chi^2$. The procedure is carried out independently for all six one-zero textures in both normal order (NO) and inverted order (IO). For each trial point, the modular forms, neutrino mass matrices, neutrino masses and mixing observables are calculated and the corresponding $\chi^2$ was evaluated. The parameter set yielding the minimum $\chi^2$ is taken as the benchmark solution for the corresponding texture and mass order. We perform a numerical scan of the complex modulus $\tau$ over the fundamental domain. The allowed regions are characterized by $\Delta \chi^2=\chi^2-\chi_{\text{min}}^2$, where $\chi^2_{\text{min}}$ denotes the minimum value obtained for the corresponding texture and mass order. Since the scan is performed in the two-dimensional $\tau$ parameter space, we adopt $\Delta\chi^2$=2.30, 6.18 and 11.83 as the 1$\sigma$, 2$\sigma$ and 3$\sigma$ confidence-level thresholds respectively. The allowed values of $tau$ are displayed in the  Re($\tau$)-Im($\tau$) plane, with the colour scale representing $\Delta\chi^2$. Thus, points satisfying $\Delta\chi^2\leq$11.83 are considered to lie within the adopted 3$\sigma$ region \cite{PDG:2024}.
\subsection{Normal Order}
We begin by investigating the viability of all the six one-zero textures ($G_1$–$G_6$) in the normal order (NO) scenario, in reproducing the low energy data consistent with $3\nu$ global oscillation through numerical analysis.
\begin{figure}[t]
    \centering
    \includegraphics[width=\textwidth]{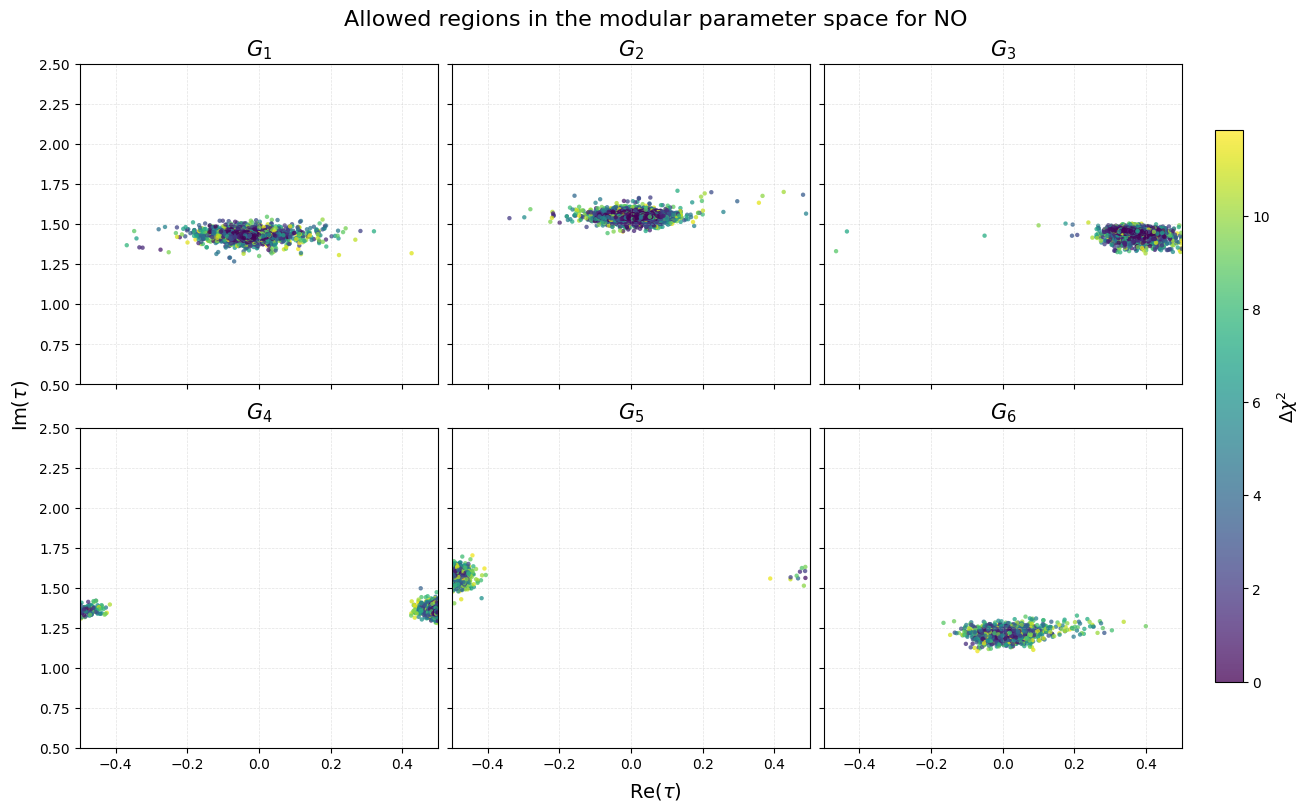}
    \caption{Allowed regions in the $\mathrm{Re}(\tau)$–$\mathrm{Im}(\tau)$ plane for all the six one-zero textures $G_1$–$G_6$ in NO scenario with the colour scale representing \(\Delta\chi^2\) in the range \(0\leq\Delta\chi^2\leq11.83\).}
    \label{fig:tau_NO}
\end{figure}
For each texture, we perform a scan over the modulus $\tau$ within the fundamental domain of modulus $\tau$, employing a $\chi^2$ analysis to identify the allowed regions in the $\tau$ space. Fig.~\ref{fig:tau_NO} presents the allowed regions in the $\operatorname{Re}(\tau)$–$\operatorname{Im}(\tau)$ plane for all the textures, with the colour scale indicating the smaller values of $\Delta\chi^2$. The darker purple corresponds to smaller values and hence better agreement with the current neutrino oscillation data. As the color changes from purple to green and yellow, the $\Delta\chi^2$ value increases, representing the parameter points with comparatively weaker agreement, although they still satisfy the selection criterion adopted in the scan. These plots illustrate the regions of the fundamental domain that remain compatible with the neutrino oscillation data within 3$\sigma$ criterion. The six textures lead to different patterns of distributions of scatter points in the $\operatorname{Re}(\tau)$–$\operatorname{Im}(\tau)$ plane. For \(G_1\), the points are concentrated around \(\operatorname{Re}(\tau)\approx -0.05\) to \(0.15\) and \(\operatorname{Im}(\tau)\approx1.4\)–\(1.5\). The \(G_2\) distribution forms a compact cluster near \(\operatorname{Re}(\tau)\approx0\) and \(\operatorname{Im}(\tau)\approx1.55\), while \(G_3\) favours positive values of \(\operatorname{Re}(\tau)\), with most points lying around \(0.35\)–\(0.45\) and \(\operatorname{Im}(\tau)\approx1.4\)–\(1.5\). For \(G_4\), two distinct clusters appear near \(\operatorname{Re}(\tau)\approx-0.45\) and \(0.45\), with \(\operatorname{Im}(\tau)\approx1.35\)–\(1.4\). For \(G_5\) texture the scattered points are concentrated near \(\operatorname{Re}(\tau)\approx-0.5\) and \(\operatorname{Im}(\tau)\approx1.55\)–\(1.65\), with a smaller cluster near the positive boundary. Finally in \(G_6\) texture, the distribution  exhibits a compact distribution around \(\operatorname{Re}(\tau)\approx0\) and \(\operatorname{Im}(\tau)\approx1.2\)–\(1.3\). These results show that the preferred regions of the modulus $\tau$ vary across the six textures, reflecting their different predictions for neutrino masses and mixing parameters. For each texture, the best-fit value is identified by locating the minimum value of the $\chi^2$ function within the scanned parameter space. The corresponding to that bestfit values of $\tau$, neutrino mixing angles, neutrino masses and mass-squared differences are presented in Table~\ref{tab:calculate_NO}.
\begin{table}[t]
\centering
\normalsize
\setlength{\tabcolsep}{4pt}
\renewcommand{\arraystretch}{1.25}
\begin{tabular}{c|c|ccc|cc|cccc}
\hline
Texture & $\tau$
& $\theta_{12}$ & $\theta_{13}$ & $\theta_{23}$
& $\Delta m_{21}^2$ & $\Delta m_{31}^2$
& $m_1$ & $m_2$ & $m_3$ & $\sum_i m_i$ \\
&
&
\makecell{$(^\circ)$} &
\makecell{$(^\circ)$} &
\makecell{$(^\circ)$} &
\makecell{$10^{-5}$\\($\mathrm{eV}^2$)} &
\makecell{$10^{-3}$\\($\mathrm{eV}^2$)} &
\makecell{($\mathrm{eV}$)} &
\makecell{($\mathrm{eV}$)} &
\makecell{($\mathrm{eV}$)} &
\makecell{($\mathrm{eV}$)} \\
\hline
$G_1$ & $-0.03+1.14i$ & 90.0 & 8.66 & 48.50 & 0.14 & 2.52 & 0.0 & 0.001 & 0.05 & 0.05 \\
$G_2$ & $-0.12+1.44i$ & 3.63 & 8.58 & 23.03 & 8.04 & 2.49 & 0.0 & 0.009 & 0.05 & 0.06 \\
$G_3$ & $-0.06+1.27i$ & 3.66 & 8.56 & 66.75 & 8.09 & 2.50 & 0.0 & 0.009 & 0.05 & 0.06 \\
$G_4$ & $0.50+1.22i$ & 36.80 & 7.65 & 35.51 & 8.50 & 2.48 & 0.0 & 0.009 & 0.05 & 0.06 \\
$G_5$ & $0.49+1.37i$ & 36.35 & 7.85 & 55.67 & 8.33 & 2.49 & 0.0 & 0.009 & 0.05 & 0.06 \\
$G_6$ & $0.49+1.54i$ & 33.65 & 8.52 & 0.66 & 7.49 & 2.49 & 0.0 & 0.008 & 0.05 & 0.06 \\
\hline
\end{tabular}

\caption{Best-fit values of the modulus $\tau$ and corresponding predictions of neutrino masses and mixing angles for the six one-zero textures in NO.}
\label{tab:calculate_NO}
\end{table}The results show that the six one-zero textures exhibit different levels of compatibility with the experimental data of neutrino mixing parameters. Regarding the mixing angles, the predicted values of $\theta_{12}$ are consistent with the experimental data for $G_5$ and $G_6$ textures, whereas the predictions for the remaining textures lie outside the allowed range. For the reactor mixing angle $\theta_{13}$, the predictions of $G_1$, $G_2$, $G_3$, and $G_6$ are in reasonable agreement with the experimental constraints, while those of $G_4$ and $G_5$ show deviations. The atmospheric mixing angle $\theta_{23}$ is compatible with the experimental range for $G_1$, whereas the predictions for the other textures exhibit varying degrees of deviation.
Turning to the mass-squared differences, the predicted values of $\Delta m_{31}^{2}$ are close to the experimentally preferred range for all six textures. However, The predicted values of $\Delta m_{21}^{2}$ are in reasonable agreement with the experimental data. In particular, the value obtained for $G_1$ is considerably smaller than the measured solar mass-squared difference, while the predictions for the other textures are generally closer to the expected scale. Regarding the neutrino mass spectrum, all six textures predict a vanishing lightest neutrino mass, $m_1=0$, in accordance with the minimal seesaw framework with two right-handed neutrinos. The remaining masses are approximately $m_2\sim 0.009~\mathrm{eV}$ and $m_3\sim 0.05~\mathrm{eV}$ for most textures, resulting in a total mass $\sum_i m_i\sim 0.06~\mathrm{eV}$, which is consistent with the cosmological constraints on the sum of neutrino masses. These mass eigenstates and the total mass values are characteristic of the normal mass order and are compatible with the general expectation of a hierarchical neutrino mass spectrum. Overall, among the six textures considered under normal order, the \(G_5\) texture exhibits the closest agreement with the experimental data, although some of its mixing parameters remain outside the \(3\sigma\) ranges. However, the deviations are relatively small compared with those obtained for several of the other textures. therefore \(G_5\) shows comparatively good overall agreement with the experimental observations among the six textures considered in NO.

\subsection{Inverted Order}

We perform a similar numerical analysis for the inverted order (IO) scenario to investigate the compatibility of the six one-zero textures with the current neutrino oscillation data.
\begin{figure}[H]
    \centering
    \includegraphics[width=0.8\textwidth]{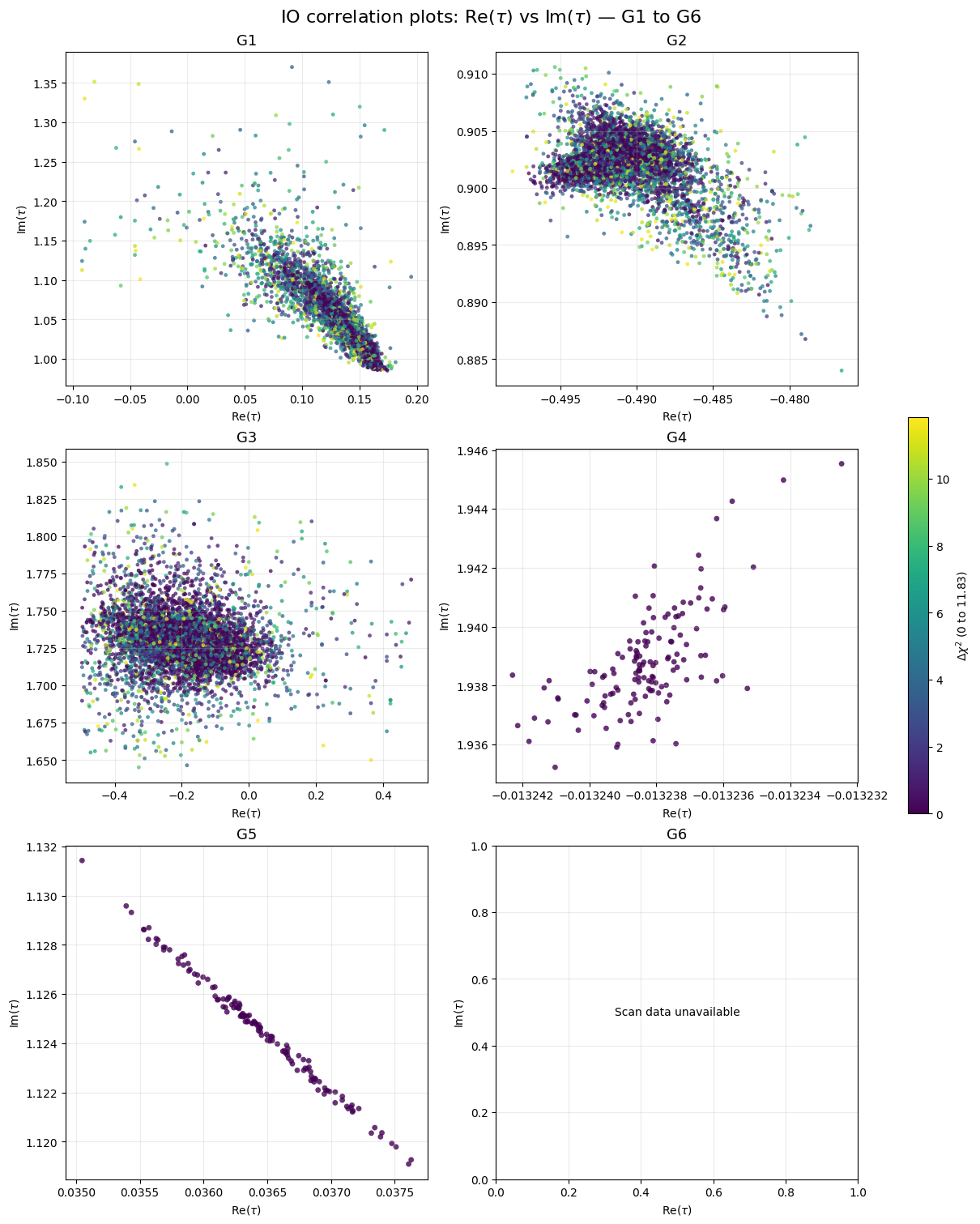}
    \caption{Allowed regions in the $\mathrm{Re}(\tau)$–$\mathrm{Im}(\tau)$ plane for all the six one-zero textures $G_1$–$G_6$ in IO scenario with the colour scale representing \(\Delta\chi^2\) in the range \(0\leq\Delta\chi^2\leq11.83\).}
    \label{fig:tau_IO}
\end{figure} The allowed regions in the $\operatorname{Re}(\tau)$--$\operatorname{Im}(\tau)$ plane are presented in Fig.~\ref{fig:tau_IO}. The allowed regions in the $\tau$ plane exhibit distinct patterns for all the six textures, indicating different preferred ranges of the complex modulus $\tau$. For $G_1$, the allowed points exhibit a negatively correlated distribution, with the main cluster concentrated around $\operatorname{Re}(\tau)\approx0.12$--$0.16$ and $\operatorname{Im}(\tau)\approx1.00$--$1.12$. In the $G_2$ texture, the scattered points form a dense cluster near the negative boundary of $\operatorname{Re}(\tau)$, whereas for $G_3$ texture, the allowed points occupy a broader region at larger values of $\operatorname{Im}(\tau)$. In the $G_4$ texture, the distribution is narrowly concentrated around $\operatorname{Re}(\tau)\approx-0.01324$ and $\operatorname{Im}(\tau)\approx1.938$--$1.945$, while in $G_5$ texture the distribution exhibits a narrow, negatively correlated band. In contrast, for $G_6$ texture, no points satisfy within $3\sigma$ criterion in inverted order. Although some observables may be consistent with experimental data at the best-fit point, the overall agreement is insufficient to satisfy the adopted criterion. For each texture, the best-fit value of $\tau$ is determined by identifying the minimum value of the $\chi^2$ function within the scanned parameter space. For this best fit values of $\tau$ corresponding the neutrino observables obtained for all the textures are then calculated and presented in Table~\ref{tab:calculate_IO}.
\begin{table}[t]
\centering
\normalsize
\setlength{\tabcolsep}{4pt}
\renewcommand{\arraystretch}{1.25}
\begin{tabular}{c|c|ccc|cc|cccc}
\hline
Texture & $\tau$
& $\theta_{12}$ & $\theta_{13}$ & $\theta_{23}$
& $\Delta m_{21}^2$ & $\Delta m_{32}^2$
& $m_1$ & $m_2$ & $m_3$ & $\sum_i m_i$ \\
&
&
\makecell{$(^\circ)$} &
\makecell{$(^\circ)$} &
\makecell{$(^\circ)$} &
\makecell{$10^{-5}$\\($\mathrm{eV}^2$)} &
\makecell{$10^{-3}$\\($\mathrm{eV}^2$)} &
\makecell{($\mathrm{eV}$)} &
\makecell{($\mathrm{eV}$)} &
\makecell{($\mathrm{eV}$)} &
\makecell{($\mathrm{eV}$)} \\
\hline
$G_1$ & $0.41+1.55i$ & 44.78 & 0.00 & 48.56 & 7.51 & -2.50 & 0.05 & 0.05 & 0.0 & 0.1 \\
$G_2$ & $-0.47+0.91i$ & 45.21 & 8.57 & 0.00 & 7.46 & -2.51 & 0.05 & 0.05 & 0.0 & 0.1 \\
$G_3$ & $0.24+1.75i$ & 45.21 & 8.57 & 90.00 & 7.46 & -2.51 & 0.05 & 0.05 & 0.0 & 0.1 \\
$G_4$ & $\mathbf{-0.01+1.38i}$ & \textbf{33.70} & \textbf{8.57} & \textbf{48.56} & \textbf{7.49} & \textbf{-2.50} & \textbf{0.05} & \textbf{0.05} & \textbf{0.0} & \textbf{0.1} \\
$G_5$ & $\mathbf{0.04+1.08i}$ & \textbf{33.64} & \textbf{8.57} & \textbf{48.56} & \textbf{7.49} & \textbf{-2.50} & \textbf{0.05} & \textbf{0.05} & \textbf{0.0} & \textbf{0.1} \\
$G_6$ & $0.005+1.00i$ & 43.25 & 8.62 & 51.53 & 7.46 & -2.51 & 0.05 & 0.05 & 0.0 & 0.1 \\
\hline
\end{tabular}
\caption{Best-fit values of the modulus $\tau$ and corresponding predictions of neutrino masses and mixing angles for the six one-zero textures in IO. The viable textures $G_4$ and $G_5$
that show agreement with the experimental data are highlighted in \textbf{bold}.}
\label{tab:calculate_IO}
\end{table}
 From these results, we can investigate the compatibility of the model predictions of neutrino parameters with global analysis data for various one-zero textures. Regarding the mixing angles, the predicted values of $\theta_{12}$ are consistent with the experimental data for the $G_4$ and $G_5$ textures, whereas the predictions for $G_1$, $G_2$, $G_3$ and $G_6$ lie outside the allowed range. For the reactor mixing angle $\theta_{13}$, the predictions of $G_2$, $G_3$, $G_4$, $G_5$ and $G_6$ are in reasonable agreement with the experimental constraints, while the prediction for $G_1$ deviates significantly from the measured value. The atmospheric mixing angle $\theta_{23}$ is compatible with the experimental range for $G_1$, $G_4$ and $G_5$, whereas the predictions for $G_2$, $G_3$ and $G_6$ lie outside the $\nu$ fit $3\sigma$ range. Turning to the mass-squared differences, the predicted values of $\Delta m_{32}^{2}$ are close to the experimentally preferred range for all six textures. Similarly, the predicted values of $\Delta m_{21}^{2}$ are in good agreement with the experimental data for all the textures. In accordance with the minimal seesaw framework with two right-handed neutrinos, the neutrino mass spectrum, all six textures predict a vanishing lightest neutrino mass, $m_3=0$. The remaining masses are approximately $m_1\sim 0.05~\mathrm{eV}$ and $m_2\sim 0.05~\mathrm{eV}$, resulting in a total mass $\sum_i m_i\sim 0.1~\mathrm{eV}$. This value is thus compatible with cosmological constraints on the sum of neutrino masses. Overall, the numerical results identify $G_4$ and $G_5$ as the most promising textures in inverted order, since their predicted mixing angles and mass-squared differences are compatible with the global data  \ref{tab:oscillation}. The remaining textures exhibit discrepancies in one or more mixing angles.
\begin{figure}
    \centering
    \includegraphics[width=1.0\linewidth]{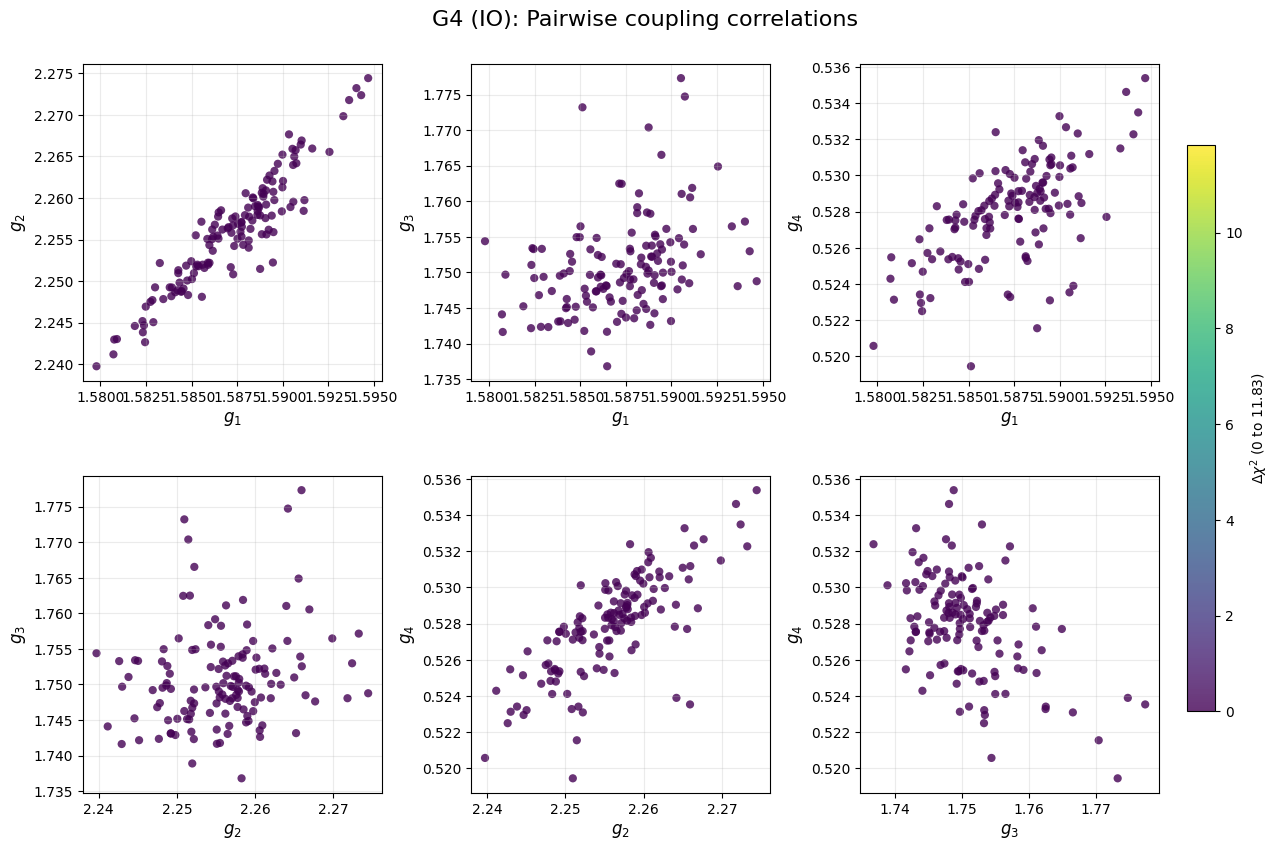}
    \caption{Pairwise correlations among the couplings \(g_1\), \(g_2\), \(g_3\) and \(g_4\) for the viable \(G_4\) texture in IO scenario with the colour scale representing \(\Delta\chi^2\) in the range \(0\leq\Delta\chi^2\leq11.83\).}
    \label{fig:G4 gi}
\end{figure}
\begin{figure}[]
    \centering
    \includegraphics[width=1.0\linewidth]{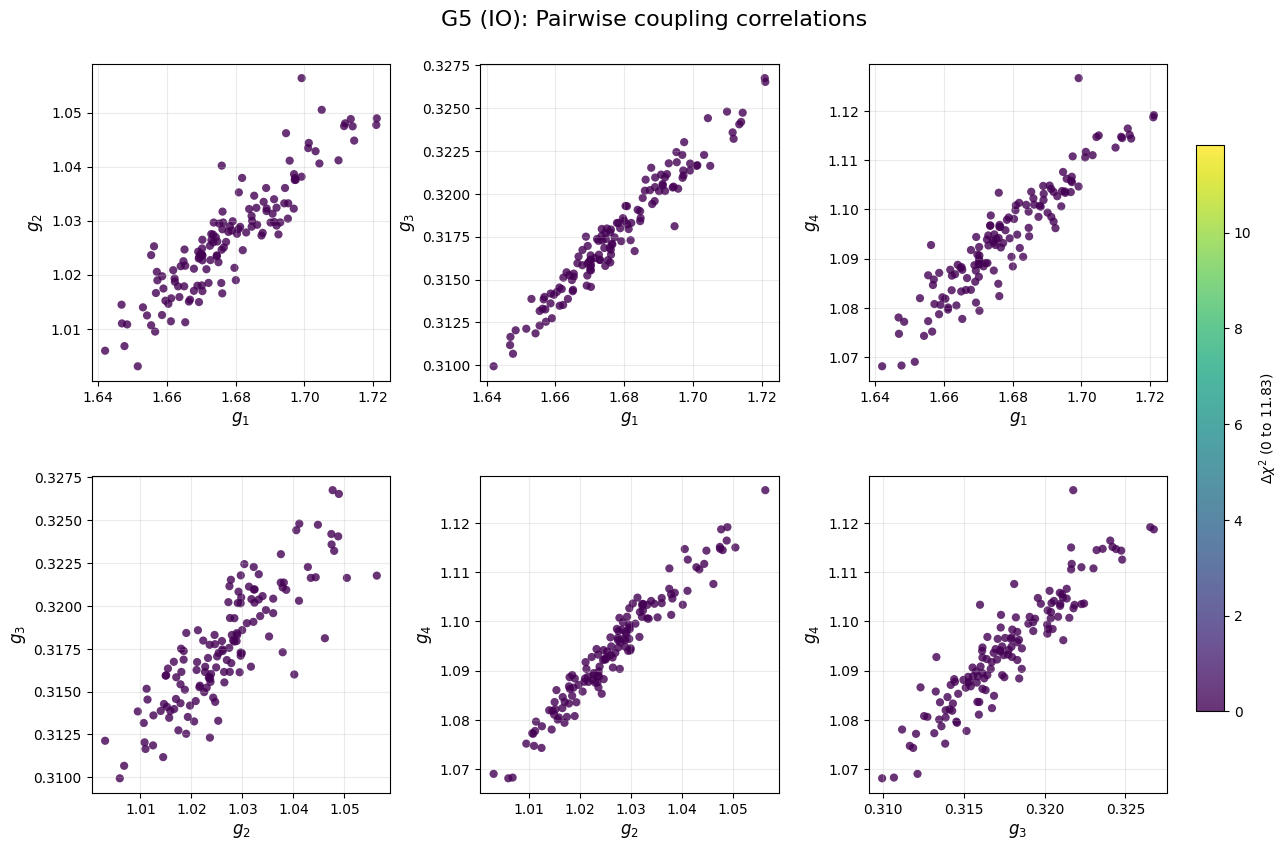}
    \caption{Pairwise correlations among the couplings \(g_1\), \(g_2\), \(g_3\) and \(g_4\) for the viable \(G_5\) texture in IO scenario with the colour scale representing \(\Delta\chi^2\) in the range \(0\leq\Delta\chi^2\leq11.83\).}
    \label{fig:G5 gi}
\end{figure}

 Since only the $G_4$ and $G_5$ textures are found to be viable under IO, we restrict our correlation analysis to these two structures. Fig.~\ref{fig:G4 gi} and \ref{fig:G5 gi} show the pairwise correlations among the dimensionless couplings $g_1$, $g_2$, $g_3$ and $g_4$ for the $G_4$ and $G_5$ textures, respectively. For the $G_4$ texture, the strongest positive correlation is observed between $g_1$ and $g_2$, while the $g_2$--$g_4$ plane also exhibits a noticeable positive trend. The remaining pairs show comparatively weaker correlations. In contrast, the $G_5$ texture exhibits more pronounced positive correlations among the couplings. In particular, $g_1$ shows strong positive correlations with $g_2$, $g_3$ and $g_4$, indicating a more consistent correlation pattern across the parameter space.
 The correlation plots provide insight into how the coupling constants vary together within the parameter space allowed by the neutrino oscillation constraints. The corresponding best-fit values of the free model parameters of the viable $G_4$ and $G_5$ textures are presented in Table~\ref{tab:bestfit}.

\begin{table}[]
\centering
\renewcommand{\arraystretch}{1.15}
\begin{tabular}{c|cc}
\hline
Parameter & $G_4$ (IO) & $G_5$ (IO) \\
\hline

$g_1$
& 2.524
& 1.771
\\

$g_2$
& 1.675
& 1.881
\\

$g_3$
& 0.909
& 0.347
\\

$g_4$
& 1.201
& 2.077
\\

$y_{\phi1}v_\phi\;(10^{15}\,\mathrm{GeV})$
& 2.097
& 2.370
\\

$y_{\phi2}v_\phi\;(10^{15}\,\mathrm{GeV})$
& 1.261
& 0.988
\\

\hline
\end{tabular}

\caption{Best-fit values of the free model parameters for the phenomenologically viable one-zero textures $G_4$ and $G_5$ in inverted order.}
\label{tab:bestfit}
\end{table}

\begin{figure}[]
    \centering
    \includegraphics[width=1.0 \textwidth]{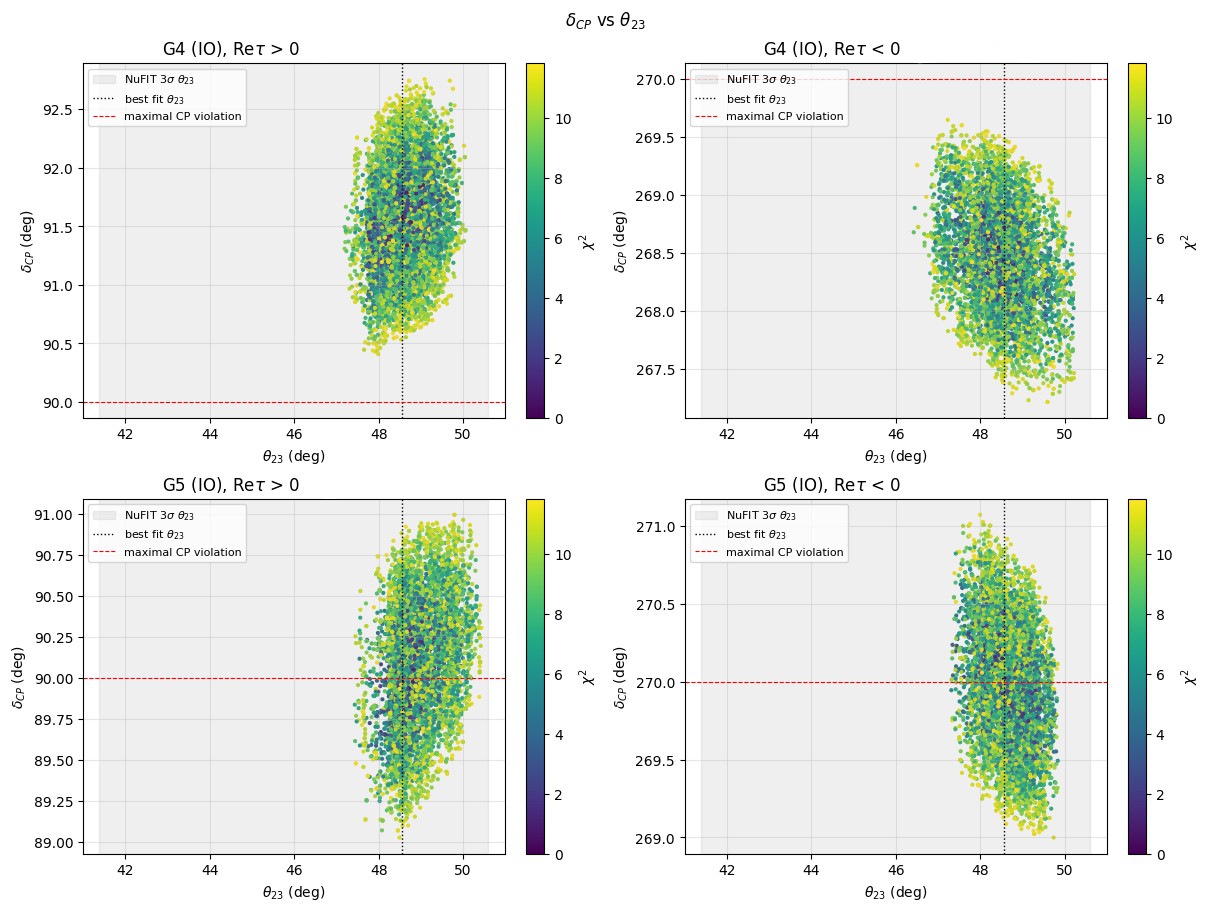}
    \caption{Correlation between $\delta$ and $\theta_{23}$ 
    for the $G_4$ and $G_5$ textures in the IO scenario for both cases when $\mathrm{Re}(\tau) > 0$ and $\mathrm{Re}(\tau) < 0$}
    \label{fig:G4G5_IO}
\end{figure}

 In particular,  the atmospheric mixing angle $\theta_{23}$ and the Dirac CP phase $\delta$ are among the important parameters for testing the phenomenological predictions of neutrino mass models, as both are not yet precisely constrained by experimental data. The sensitivity of $\theta_{23}$ arises from its unresolved octant ambiguity, namely, whether it lies in the lower or upper octant, while the Dirac CP phase $\delta$ remains comparatively less constrained~\cite{Sugama2024}. Among the six one-zero textures considered in our analysis, only the $G_4$ and $G_5$ textures in inverted order reproduce the experimental neutrino oscillation parameters within the $3\sigma$ criteria. Therefore, we focus on these two textures to investigate the correlation between $\delta$ and $\theta_{23}$. For each texture, we vary the model parameters around the corresponding best-fit solution and retain the samples satisfying the allowed parameter ranges, the modular-domain condition and the adopted \(\chi^2\) criterion. This correlation provides a useful way to examine the distinct phenomenological features of the two viable textures, particularly their implications for Dirac CP and the octant of \(\theta_{23}\). Figure~\ref{fig:G4G5_IO} presents the correlation between  $\delta$ and $\theta_{23}$ for the $G_4$ and $G_5$ textures in IO scenario. The allowed parameter space is obtained by scanning over all the free parameters, subject to the condition $\Delta\chi^2\leq 11.83$. The allowed solutions exhibit two distinct scenarios corresponding to $\mathrm{Re}(\tau)>0$ and $\mathrm{Re}(\tau)<0$, which are related by the transformation $\tau\rightarrow-\tau^{*}$. Under this transformation, the modular forms satisfy $Y(-\tau^{*})=Y(\tau)^{*}$, leading to the complex conjugation of the neutrino mass matrix. Consequently, the neutrino masses, mixing angles remain unchanged, whereas the Dirac CP phase transforms as $\delta\rightarrow (2\pi-\delta)$. 

 For both textures, the allowed scattered points of $\delta$ lie close to the maximal CP-violating values of $90^\circ$ and $270^\circ$. Specifically, for the $G_4$ texture, we obtain $\delta\simeq90.4^\circ$--$92.7^\circ$ for $\mathrm{Re}(\tau)>0$ and $\delta\simeq267.3^\circ$--$269.6^\circ$ for $\mathrm{Re}(\tau)<0$. Similarly, for the $G_5$ texture, the corresponding ranges are $\delta\simeq88.9^\circ$--$91.0^\circ$ and $\delta\simeq269.0^\circ$--$271.1^\circ$, respectively. These values correspond to $|\sin\delta|\simeq1$ and $|J_{\rm CP}|\simeq0.033$, indicating nearly maximal CP violation. The atmospheric angle in the allowed region lies in the upper octant, $\theta_{23}\simeq 45.9^\circ$--$50.0^\circ$ for $G_4$ and $46.1^\circ$--$50.5^\circ$ for $G_5$, for both signs of $\mathrm{Re}(\tau)$. It is worth noting that the global NuFIT 6.0 data (Table~\ref{tab:oscillation}) indicates a near maximal value of $\delta$ centered at $270^\circ$ in the IO scenario along with a preference for $\theta_{23}$ lying in the second octant. In this context the model predictions on $\theta_{23}$ and $\delta$ of both $G_4$ and $G_5$ textures are quite interesting.

 \section{Summary and discussion}

\indent Modular $A_4$ flavor symmetry has emerged as an increasingly explored framework for understanding the origin of neutrino masses and the observed pattern of lepton flavor mixing. The minimal Type-I seesaw mechanism offers a simple realization of light Majorana neutrino masses with two right-handed neutrinos, while texture-zero conditions impose additional constraints on the neutrino mass matrix. In this work, we have investigated the realization of one-zero textures of the effective Majorana neutrino mass matrix within a modular \(A_4\)-symmetric framework using minimal Type-I seesaw mechanism. By employing suitable assignments of \(A_4\) representations, modular weights and modular forms, we have constructed all six independent one-zero texture structures, \(G_1\)–\(G_6\). An important feature of the present framework is the role played by the additional flavon field in realizing different texture structures. The textures $G_1$, $G_2$ and $G_3$ are obtained without introducing any additional flavon field. In contrast, the realization of $G_4$, $G_5$ and $G_6$ requires an additional flavon field $\phi$, transforming as a singlet under $A_4$.

We have performed a numerical analysis of all six textures for both normal order (NO) and inverted order (IO), comparing the predicted neutrino masses, mixing angles and mass-squared differences with the experimental constraints from NuFIT 6.0. Although the mass-squared differences are reproduced in accordance with NuFIT 6.0 data for several textures, discrepancies in the mixing angles restrict their phenomenological viability. In particular, \(G_4\) and \(G_5\) in IO scenario are found to be compatible with the observed oscillation constraints within the \(3\sigma\) ranges. For these viable textures, we identify the numerical values of the modulus $\tau$, for which the model successfully reproduces the neutrino oscillation observables within the experimental ranges. $G_4$ texture admits viable solutions around $\tau$ = $-0.01+1.38i$, while the $G_5$ texture yields viable solutions around $\tau$ = $0.04+1.08i$. We have further examined the correlations among the dimensionless couplings \(g_1\), \(g_2\), $g_3$ and \(g_4\). The sampled parameter points reveal distinct correlation patterns for the two textures. The \(G_5\) texture exhibits predominantly positive pairwise trends, whereas \(G_4\) displays a more varied correlation structure, with some coupling pairs showing weaker correlation. These results characterize how the model parameters vary within the allowed regions and provide a comparative understanding of the parameter space associated with the two viable textures.

We have also investigated the correlation between the atmospheric mixing angle $\theta_{23}$ and
the Dirac CP phase $\delta$ for $G_4$ and $G_5$ textures in IO. Both textures can predict values of $\theta_{23}$, lying in the upper octant and concentrated around $48.5^\circ$. Corresponding to this prediction of $\theta_{23}$, both the textures can predict near maximal values of $\delta$ centered at $90^\circ$ / $270^\circ$ depending on the sign of Re $(\tau)$. These model predictions of $\theta_{23}$ and $\delta$ are quite attractive in connection to the global NuFIT 6.0 data in the IO scenario. We find that both $G_4$ and $G_5$ textures yield a value $|J_{CP}|\simeq 0.033$ in consistent with near maximal CP violation.

In conclusion, the study reveals that although various one zero texture Majorana neutrino mass matrices could be realized in the modular $A_4$ framework using minimal seesaw, all the textures do not lead to consistent prediction of neutrino data. The numerical viability of \(G_4\) and \(G_5\) in IO scenario, together with their distinct predictions of $\theta_{23}$ vs $\delta$ correlation, highlights the predictive potential of this approach. Further, investigations could examine the implications of these viable textures for the effective Majorana mass governing neutrinoless double-beta decay, as well as their compatibility with future neutrino-oscillation measurements and other low-energy observables.

\bibliographystyle{unsrt}
\bibliography{references}

\end{document}